%% file: sample631.tex
\RequirePackage{silence}
\documentclass[twocolumn]{aastex631}
\usepackage{hyperref}
\usepackage{graphicx}
\usepackage{microtype}
\usepackage{multirow}
\usepackage[left]{lineno}
\newcommand{\src}{1LHAASO~J2005$+$3050}

\newcommand{\psr}{PSR J2006+3102}

\newcommand\g{$\gamma$-ray}

\newcommand\gs{$\gamma$-rays}

\begin{document}

\raggedbottom

\title{A Pulsar Halo Candidate around PSR J2006+3102 Observed with LHAASO}

\input{authorlist}

\begin{abstract}

We present observations of the extended \g\ source \src\ based on more than three years of data from the Large High Altitude Air Shower Observatory (LHAASO).
The source is detected at TS $> 130$, corresponding to a statistical significance greater than $10\sigma$.
Morphological fits with a Gaussian model yield extensions of $0.307^\circ \pm 0.032^\circ$ in the approximately 1--20~TeV band and $0.171^\circ \pm 0.066^\circ$ above 20~TeV, suggesting an energy-dependent morphology.
These observations support the interpretation of \src\ as a pulsar halo candidate powered by the middle-aged \g\ pulsar \psr.
No extended GeV counterpart or X-ray counterpart is detected in the multiwavelength analysis.
These results add a candidate to the growing sample of pulsar halos and provide further insight into cosmic-ray propagation in the interstellar medium.

\end{abstract}


\section{Introduction} \label{sec:intro}


The environment of a pulsar evolves significantly over time.
Initially embedded in its host supernova remnant (SNR), the pulsar can eventually escape into the interstellar medium (ISM) because of its kick velocity and form a bow-shock pulsar wind nebula (PWN).
Theoretical studies suggest that some of the particles accelerated in the nebula can escape and propagate through the ISM, forming an extended TeV-emitting structure known as a ``TeV halo'' (also referred to as a ``pulsar halo'') \citep{Giacinti2020,Sudoh2021}.
Such halos provide a powerful probe of cosmic-ray (CR) propagation in the Galaxy.

The HAWC Collaboration detected extended \g\ emission around the Geminga and Monogem pulsars \citep{Abeysekara2017}.
The diffusion coefficient inferred from the spatial extent of these halos at TeV energies is about two orders of magnitude lower than the average Galactic value inferred from cosmic-ray propagation models \citep{yuan2017propagation}.
As the sensitivity of TeV \g\ instruments has improved, additional pulsar halos have been reported, including those associated with PSR~J0359$+$5414 \citep{Albert2023} and PSR~J0622$+$3749 \citep{aharonian2021extended}.
However, the mechanisms responsible for the formation of slow-diffusion zones around pulsars remain uncertain.
Proposed explanations include self-generated turbulence \citep{evoli2018self}, the influence of the parent SNR \citep{fang2019possible}, and anisotropic diffusion \citep{yan2022prospect}.
The origin of diffusion suppression therefore remains under debate.

LHAASO plays an important role in searches for pulsar halos.
Its first catalog reported 90 sources \citep{Cao2024}, many of which may be pulsar halo candidates.
In particular, \src\ is a promising candidate because of its spatial association with \psr.
The unidentified HAWC source 3HWC~J2005$+$311 is offset by $0.32^\circ$ from the LHAASO source position \citep{Albert2020}.

\psr\ has a dispersion-measure distance of $d = 6.03\,\mathrm{kpc}$, a characteristic age of $\tau_c = 104\,\mathrm{kyr}$, and a spin-down power of $\dot{E} = 2.2 \times 10^{35}\,\mathrm{erg\,s^{-1}}$ \citep{Nice2013,Yao2017}.
It is included in the third \textit{Fermi} Large Area Telescope (LAT) catalog of \g\ pulsars \citep{Smith2023} and in the fourth Fermi-LAT source catalog as 4FGL~J2006.2$+$3102 \citep{Abdollahi2020}.
Its age and spin-down power make it a plausible source of a pulsar halo, according to the criteria discussed by \citet{Giacinti2020}.

The paper is organized as follows.
Section~\ref{sec:data} describes LHAASO, the analysis methods, and the results.
Section~\ref{sec:mwl} presents the multiwavelength analysis.
Section~\ref{sec:discuss} discusses the origin of \src\ and its association with \psr.
Section~\ref{sec:conclu} summarizes our conclusions.

\section{LHAASO Data Analysis} \label{sec:data} 

\subsection{LHAASO Experiment}

LHAASO is a cosmic-ray observatory located at an altitude of approximately 4410~m in Daocheng, Sichuan Province, China \citep{2022ChPhC..46c0001M}.
It is designed to investigate the origins of cosmic rays and probe high-energy astrophysical phenomena.
The observatory consists of the Water Cherenkov Detector Array (WCDA), the Kilometer Square Array (KM2A), and the Wide Field-of-view Cherenkov Telescope Array (WFCTA).
These instruments enable observations of \gs\ with energies from hundreds of GeV to the PeV range.

KM2A, optimized for \gs\ above 10~TeV, covers $1.3\,\mathrm{km^2}$ and comprises 5195 electromagnetic particle detectors (EDs) and 1188 muon detectors (MDs).
It detects air showers by measuring secondary particles produced when high-energy \gs\ interact with the atmosphere.
WCDA targets \gs\ in the TeV energy range and consists of three pools covering $78{,}000\,\mathrm{m^2}$, filled with purified water and equipped with 3120 photomultiplier tube (PMT) units.
These units detect Cherenkov light emitted by relativistic particles passing through the water, enabling the reconstruction of shower energies and arrival directions.
This work uses WCDA data from March 5, 2021, to July 31, 2024, and KM2A data from July 20, 2021, to July 31, 2024.

\subsection{Analysis Method}

WCDA events are binned by the number of fired PMT units, $N_{\mathrm{hit}}$, with bins of 100--200, 200--300, 300--500, 500--800, and $>800$.
Higher $N_{\mathrm{hit}}$ bins correspond to higher median energies.
KM2A events are binned by reconstructed energy, $E_{\mathrm{rec}}$, using intervals of 1.2--1.4, 1.4--1.6, 1.6--1.8, 1.8--2.0, and 2.0--2.2 in $\log_{10}(E_{\mathrm{rec}}/\mathrm{TeV})$.
Further details of event reconstruction are provided by \citet{2021ChPhC..45h5002A,2021ChPhC..45b5002A}.

All reconstructed events are projected onto a sky map in equatorial coordinates with a pixel size of $0.1^\circ \times 0.1^\circ$.
Although $\gamma$/hadron discrimination removes most cosmic-ray events, the selected sample remains dominated by cosmic rays.
We estimate the background using the direct integration method introduced by \citet{2004ApJ...603..355F}.

We use a maximum-likelihood method to analyze the sky map.
The likelihood is the probability of observing the data $\vec{N}$ for a given set of model parameters $\vec{\theta}$:

\begin{equation}
\mathcal{L}(\vec{\theta} \mid \vec{N}) = \prod_i \prod_j P(N_{ij}; \lambda_{ij}),
\end{equation}

where the products run over energy bins $i$ and pixels $j$ within the region of interest (ROI).
Here, $P(N_{ij}; \lambda_{ij})$ is the Poisson probability of observing $N_{ij}$ events for an expected count $\lambda_{ij}$.
The expected count, $\lambda_{ij} = b_{ij} + \gamma_{ij}$, is the sum of the background contribution $b_{ij}$ and the source contribution $\gamma_{ij}$ predicted by the model.

The source contribution $\gamma_{ij}$ is obtained by convolving a model, which may contain multiple sources, with the instrument response functions of WCDA and KM2A.
Each source has a power-law spectrum, $\mathrm{d}N/\mathrm{d}E = F_0(E/E_0)^{-\alpha}$, where $F_0$ is the flux normalization at the pivot energy $E_0$ and $\alpha$ is the spectral index.
We adopt $E_0 = 3\,\mathrm{TeV}$ for WCDA and $E_0 = 40\,\mathrm{TeV}$ for KM2A.
The source position is specified by its right ascension (RA) and declination (Dec).
The morphology is modeled as a Gaussian, $f(\theta) \propto (2\pi\sigma^2)^{-1}\exp[-\theta^2/(2\sigma^2)]$, where $\sigma$ is the angular width and $\theta$ is the angular distance from the source center.

To evaluate the detection significance, we define the test statistic as $\mathrm{TS} = 2\ln[\mathcal{L}_1(\vec{\theta})/\mathcal{L}_0]$, where $\mathcal{L}_1(\vec{\theta})$ and $\mathcal{L}_0$ are the maximum likelihoods under the alternative and null hypotheses, respectively.
Under the conditions of Wilks' theorem \citep{wilks1938large}, TS follows a $\chi^2$ distribution with degrees of freedom equal to the difference in the numbers of free parameters between the two hypotheses.

The ROI is a rectangle spanning RA from $297.5^\circ$ to $305.5^\circ$ and Dec from $27.0^\circ$ to $35.0^\circ$.
Because this region contains multiple sources, simultaneous modeling is required to characterize the emission from \src.
The initial model includes sources from the 1LHAASO catalog \citep{Cao2024}, with their spectral and morphological parameters allowed to vary.
After the initial fit, we inspect the residual map and add a source at the position with the highest significance.
This procedure is repeated until no additional source yields $\Delta\mathrm{TS} > 25$.
For each added source, $\Delta\mathrm{TS} = 2\ln(\mathcal{L}_{N+1}/\mathcal{L}_N)$, where $\mathcal{L}_{N+1}$ and $\mathcal{L}_N$ are the maximum likelihoods for models with and without that source, respectively.

The ROI also contains Galactic diffuse emission (GDE).
Following \citet{cao2025diffusewcda}, we model its spatial morphology using the Galactic dust distribution observed by \textit{Planck} \citep{aghanim2016planck}.
We adopt the smoothly broken power-law (SBPL) spectrum used in that study, leaving only its normalization free and fixing all other spectral parameters to the reported values.

\subsection{Results}

\begin{figure*}[t]
    \centering
    \includegraphics[width=0.49\linewidth]{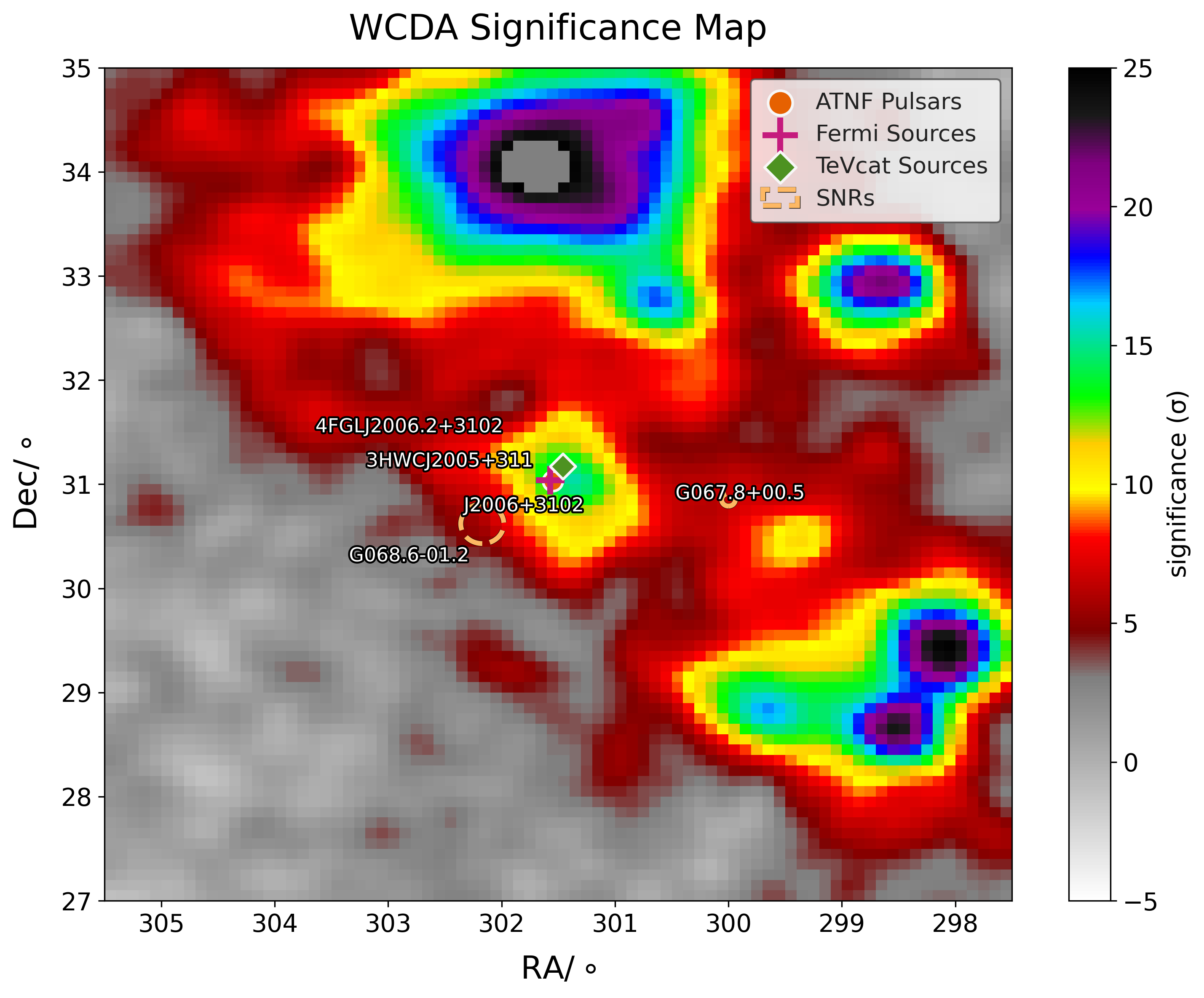}
    \includegraphics[width=0.49\linewidth]{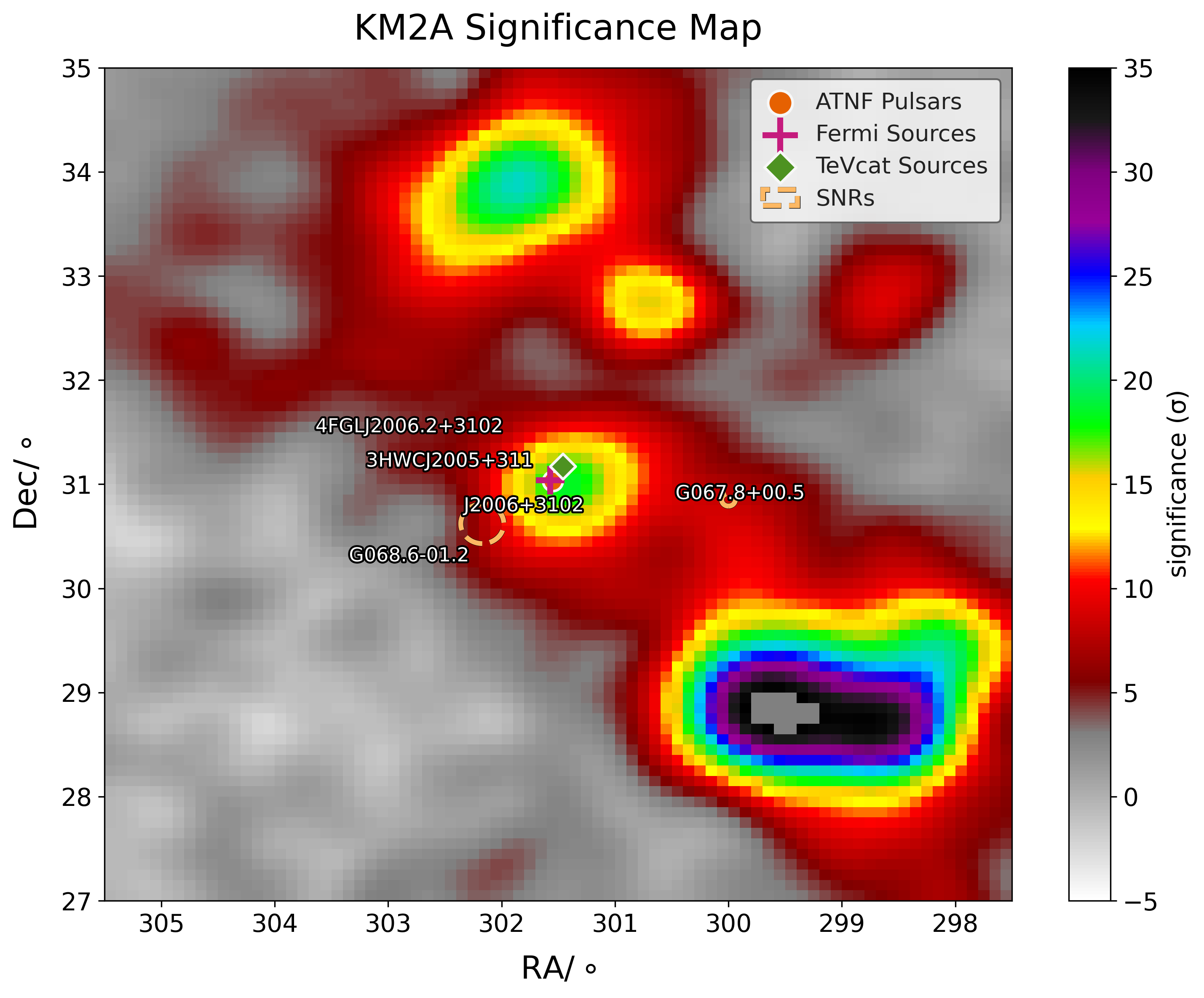}
    \includegraphics[width=0.49\linewidth]{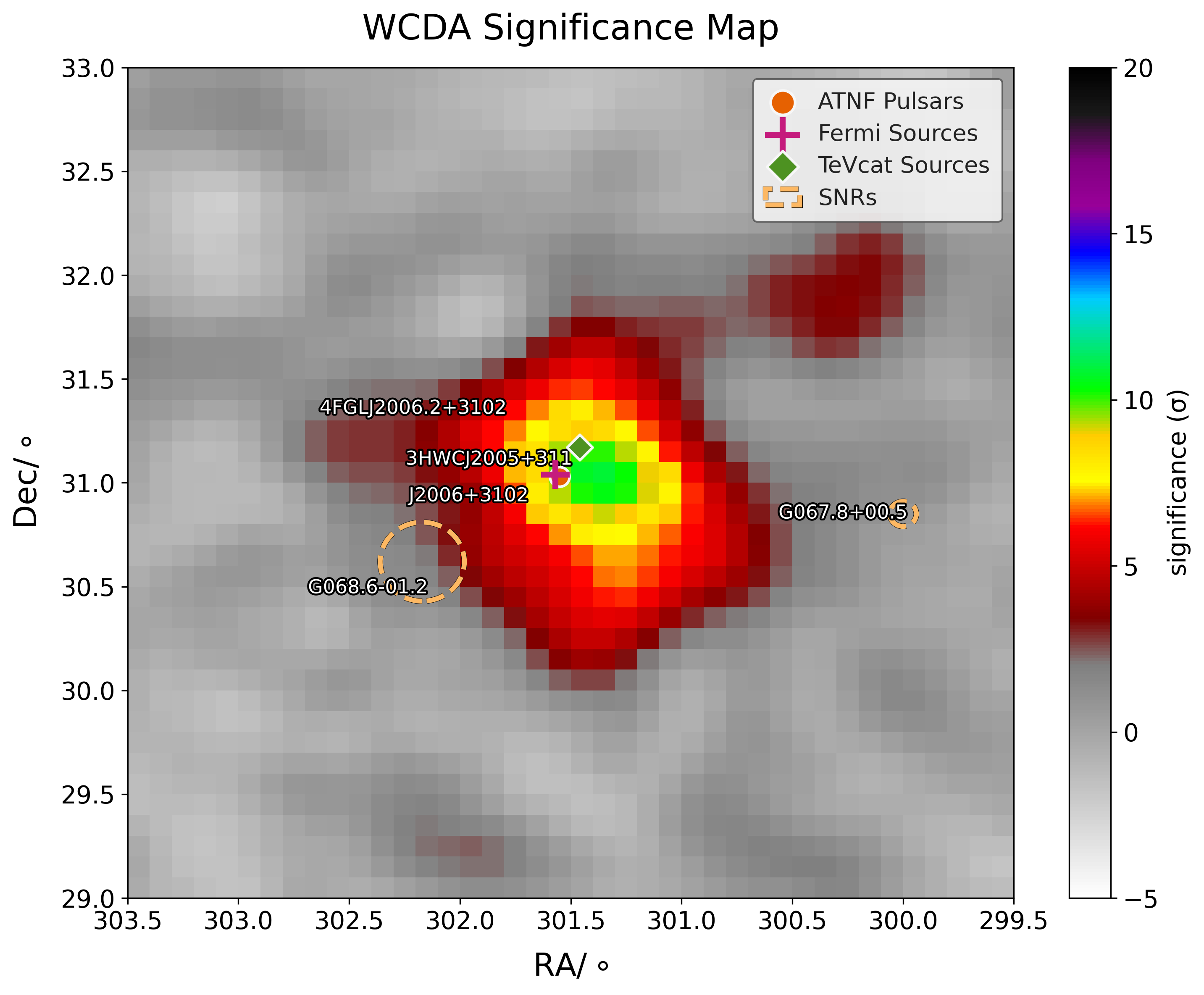}
    \includegraphics[width=0.49\linewidth]{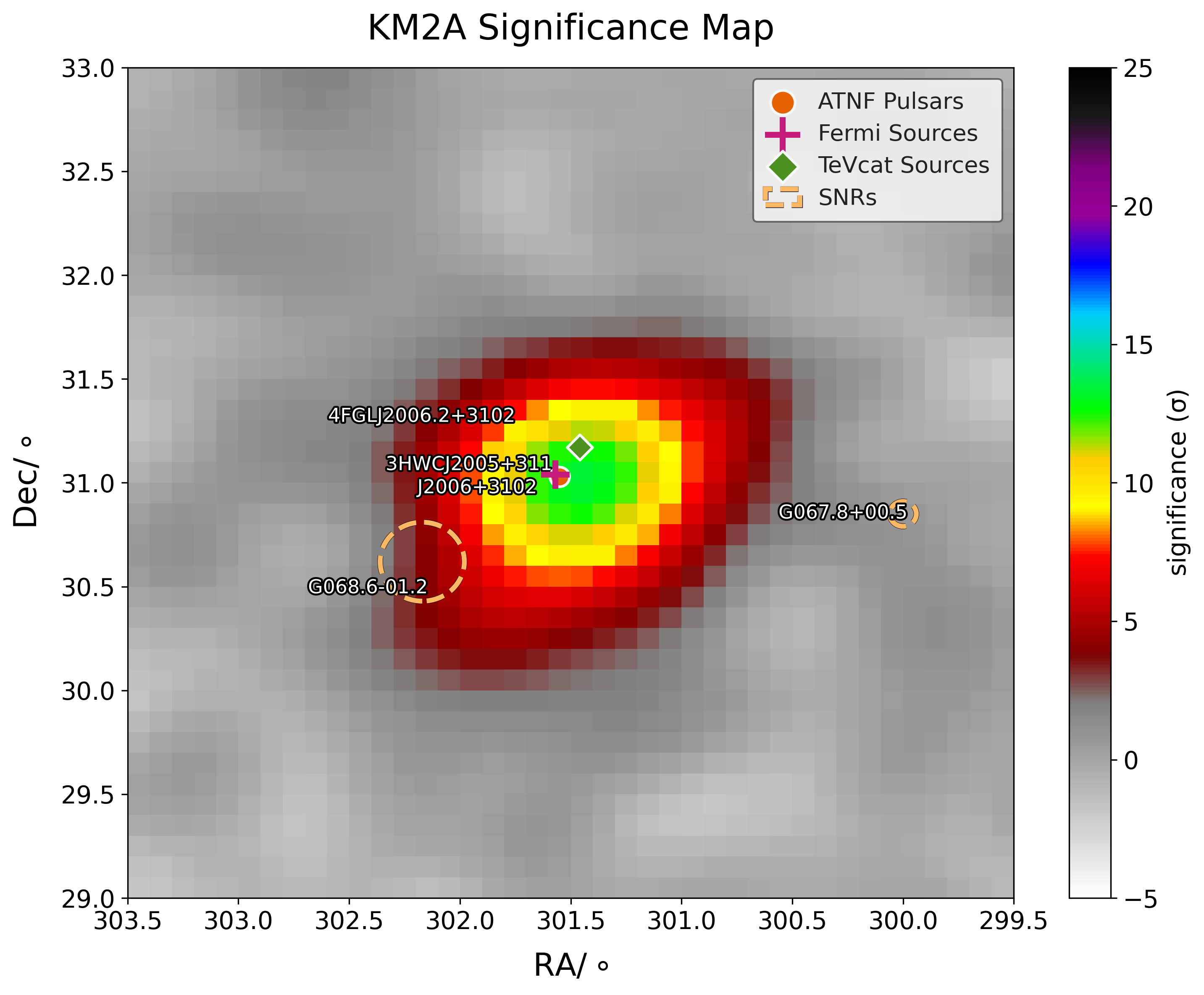}
\caption{Significance maps for WCDA (left) and KM2A (right). The upper panels cover the full ROI; the lower panels show a $4^\circ \times 4^\circ$ region centered on \src\ after subtracting other modeled sources. Nearby sources from multiwavelength catalogs are overlaid: orange circles denote pulsars from the ATNF Pulsar Catalogue \citep{manchester2005australia}, magenta crosses denote sources from the fourth Fermi-LAT source catalog \citep{abdollahi2022incremental,ballet2023fermi}, green diamonds denote very-high-energy sources from TeVCat \citep{2008ICRC....3.1341W}, and orange dashed outlines denote SNRs \citep{2025JApA...46...14G}.}
    \label{fig:significance}
\end{figure*}

\begin{figure*}[t]
    \centering
    \includegraphics[width=0.65\linewidth]{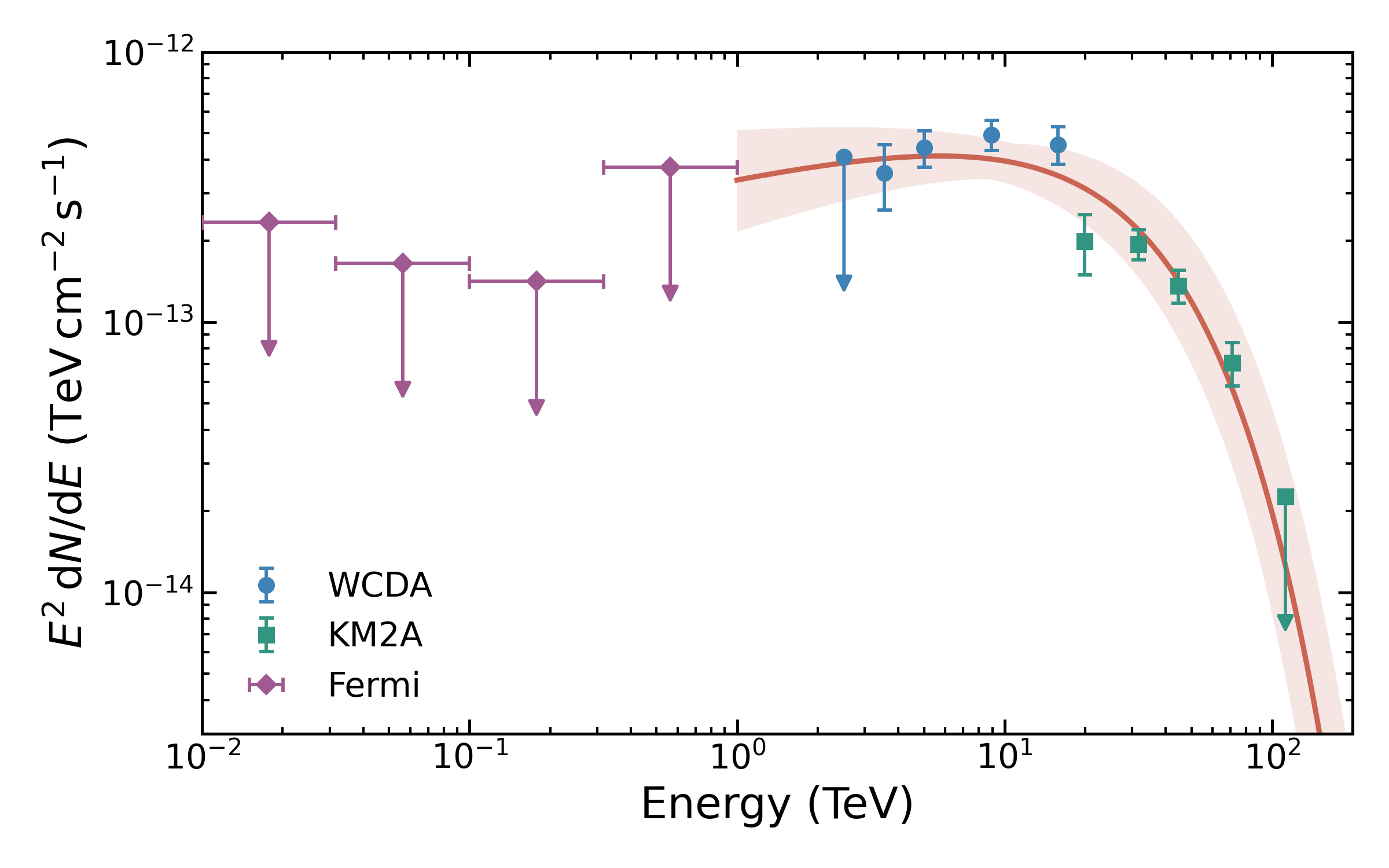}
\caption{Spectral energy distribution of \src. Blue circles and green squares denote WCDA and KM2A flux points, respectively; arrows mark upper limits, and purple diamonds indicate Fermi-LAT upper limits. The solid red curve shows the best-fit cutoff power-law model to the joint WCDA--KM2A data, and the shaded band indicates its $1\sigma$ confidence interval.}
    \label{fig:spectrum}
\end{figure*}

Figure~\ref{fig:significance} shows the significance maps within the ROI.
The left and right panels show the WCDA and KM2A results, respectively.
The upper panels cover the full ROI, whereas the lower panels show a $4^\circ \times 4^\circ$ region around \src\ after subtracting the contributions of all other modeled sources.
Nearby sources from multiwavelength catalogs are shown with different marker colors and shapes \citep{manchester2005australia,abdollahi2022incremental,ballet2023fermi,2008ICRC....3.1341W,2025JApA...46...14G}, as described in the figure caption.
Figure~\ref{fig:spectrum} presents the spectral energy distribution (SED) of \src, including the joint WCDA--KM2A measurements and Fermi-LAT upper limits at the 95\% confidence level.
The WCDA and KM2A measurements are jointly fitted with a cutoff power-law model:
\begin{equation}
\frac{\mathrm{d}N}{\mathrm{d}E} = F_0 \left(\frac{E}{E_0}\right)^{-\alpha} \exp\left(-\frac{E}{E_b}\right),
\end{equation}
where $F_0$ is the normalization at the pivot energy $E_0$, $\alpha$ is the spectral index, and $E_b$ is the cutoff energy.
The best-fit parameters are $F_0 = (5.83 \pm 0.78) \times 10^{-15}\,\mathrm{cm^{-2}\,s^{-1}\,TeV^{-1}}$ at $E_0 = 10\,\mathrm{TeV}$, $\alpha = 1.78 \pm 0.14$, and $E_b = 25.7 \pm 4.1\,\mathrm{TeV}$.
The shaded region represents the $1\sigma$ confidence interval.

Table~\ref{tab:parameters} lists the best-fit parameters and statistical uncertainties for \src.
The Gaussian model rows correspond to fits assuming a Gaussian morphology.
The best-fit source positions from WCDA and KM2A differ by approximately $0.06^\circ$, and the Gaussian widths are $0.307^\circ$ and $0.171^\circ$, respectively.
The smaller width measured by KM2A suggests an energy-dependent extension, consistent with a pulsar halo interpretation.
To investigate this possibility, we refit the data using the surface brightness profile adopted by \citet{aharonian2021extended}, hereafter referred to as the halo model:

\begin{equation}
    f(\theta) \propto \frac{1}{\theta_d (\theta + 0.085 \theta_d)} \exp \left[ -1.54 \left( \frac{\theta}{\theta_d} \right)^{1.52} \right].
\end{equation}

The parameter $\theta_d$ is related to the diffusion coefficient in the source environment (see Section~\ref{sec:discuss}).
The halo model yields no significant change in the source position, with best-fit values of $\theta_d = 0.82^\circ$ for WCDA and $0.56^\circ$ for KM2A.
These parameters are also listed in Table~\ref{tab:parameters}, whose final two columns give TS and $\Delta\mathrm{AIC}$.
Using a $\chi^2$ distribution with five degrees of freedom, the TS values correspond to detection significances above $10\sigma$.
We compare the Gaussian and halo models using the Akaike information criterion (AIC) \citep{liddle2007information}, defined as
 
\begin{equation}
\mathrm{AIC} = 2k - 2\ln\mathcal{L},
\end{equation}
 
where $\mathcal{L}$ is the maximum likelihood and $k$ is the number of free parameters.
Because the Gaussian and halo models are not nested, Wilks' theorem cannot be used to compare them.
We therefore use AIC rather than TS for model comparison.
The AIC differences modestly favor the halo model, but are not decisive.

\begin{table*}[t]
\centering
\small
\setlength{\tabcolsep}{3pt}
\begin{tabular}{@{}llccccccc@{}}
\hline\hline
Model & Detector & RA & Dec & $\sigma/\theta_d$ & $F_0$ & $\alpha$ & TS & $\Delta\mathrm{AIC}$ \\
 & & ($^\circ$) & ($^\circ$) & ($^\circ$) & & & & \\
\hline
\multirow{2}{*}{Gaussian} & WCDA & $301.388 \pm 0.046$ & $30.980 \pm 0.045$ & $0.307 \pm 0.032$ & $0.439 \pm 0.059$ & $2.117 \pm 0.088$ & 147.37 & 0 \\
 & KM2A & $301.451 \pm 0.042$ & $30.988 \pm 0.038$ & $0.171 \pm 0.066$ & $0.72 \pm 0.12$ & $3.19 \pm 0.14$ & 131.31 & 0 \\
\hline
\multirow{2}{*}{Halo} & WCDA & $301.376 \pm 0.047$ & $31.009 \pm 0.046$ & $0.82 \pm 0.14$ & $0.501 \pm 0.093$ & $2.123 \pm 0.087$ & 151.12 & $3.75$ \\
 & KM2A & $301.443 \pm 0.045$ & $30.979 \pm 0.042$ & $0.56 \pm 0.17$ & $0.89 \pm 0.15$ & $3.17 \pm 0.13$ & 132.73 & $1.42$ \\
\hline
\end{tabular}
\caption{Best-fit parameters and statistical uncertainties for \src. RA and Dec specify the source position. The extension parameter is $\sigma$ for the Gaussian model and $\theta_d$ for the halo model. The flux normalization $F_0$ is evaluated at $E_0 = 3\,\mathrm{TeV}$ for WCDA and $E_0 = 40\,\mathrm{TeV}$ for KM2A. Its units are $10^{-13}\,\mathrm{cm^{-2}\,s^{-1}\,TeV^{-1}}$ for WCDA and $10^{-16}\,\mathrm{cm^{-2}\,s^{-1}\,TeV^{-1}}$ for KM2A. Detection significances are estimated from TS using a $\chi^2$ distribution with five degrees of freedom. $\Delta\mathrm{AIC}$ is defined as the AIC of the Gaussian model minus that of the listed model.}
\label{tab:parameters}
\end{table*}

\begin{figure*}[t]
    \centering
    \includegraphics[width=0.49\linewidth]{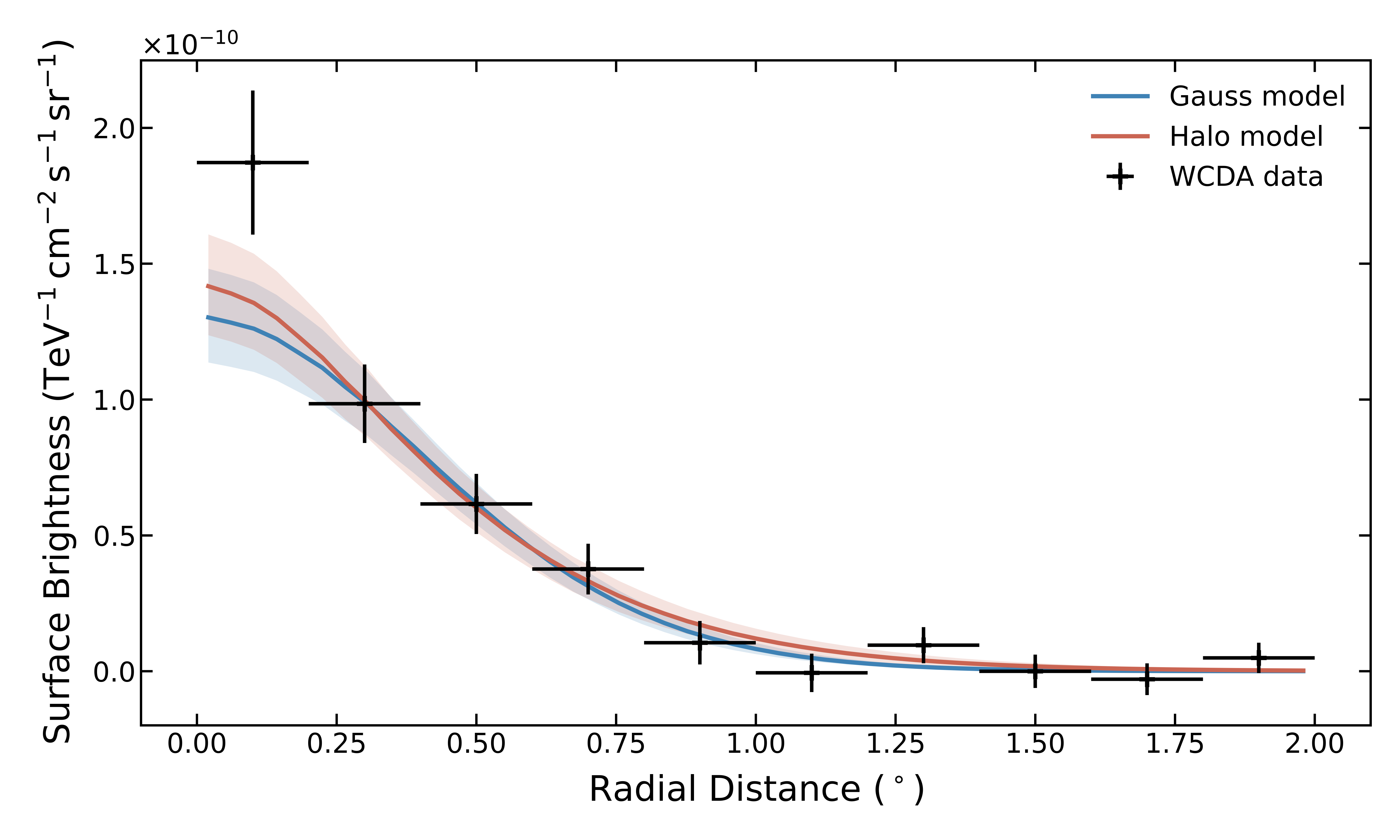}
    \includegraphics[width=0.49\linewidth]{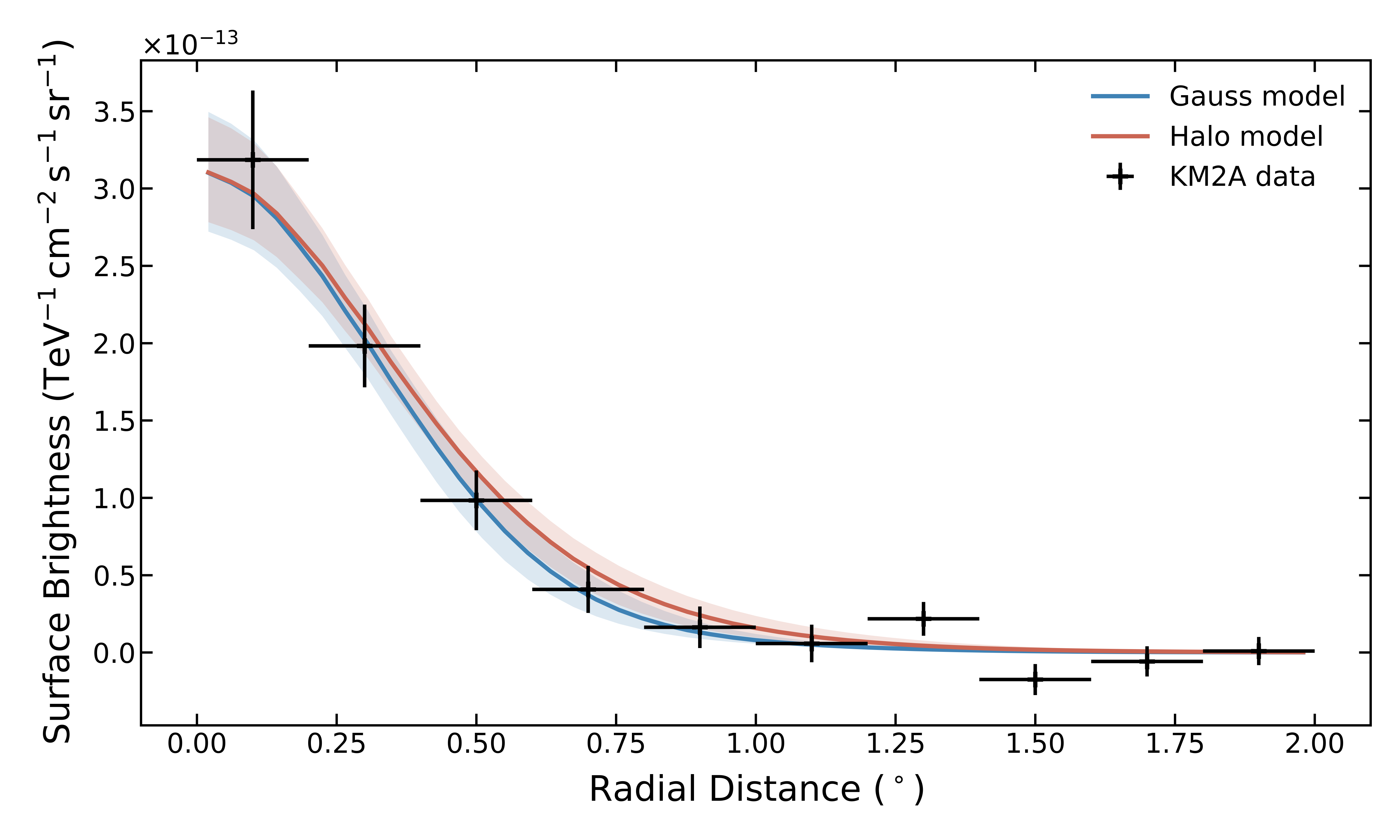}
\caption{Surface brightness profiles of the \g\ emission measured by WCDA (left) and KM2A (right). The blue and red solid lines represent the best-fit Gaussian and halo models, respectively, convolved with the corresponding detector PSF. The shaded regions indicate the $1\sigma$ confidence intervals.}
    \label{fig:sbp}
\end{figure*}

Figure~\ref{fig:sbp} shows the one-dimensional surface brightness profiles, expressed as the flux normalization per unit solid angle, $\mathrm{d}F_0/\mathrm{d}\Omega$, as a function of angular distance $\theta$ from the source centroid.
The black points are obtained by fitting the flux in concentric annuli of width $0.2^\circ$ centered on the best-fit position for each detector.
The blue and red lines show the best-fit Gaussian and halo models, respectively, convolved with the corresponding detector point-spread function (PSF).
The shaded bands indicate the $1\sigma$ confidence intervals.

Systematic uncertainties were investigated in detail by \citet{Cao2024}.
The pointing uncertainty is approximately $0.04^\circ$ for both WCDA and KM2A.
The systematic uncertainty in the source extension is $0.05^\circ$ for WCDA and $0.08^\circ$ for KM2A.
The flux uncertainty is 8\% for WCDA and 7\% for KM2A, and the spectral-index uncertainty is 0.02 for both detectors.
Differences between separate fits to the two detectors and the joint fit introduce additional systematic uncertainties: approximately $0.02^\circ$ in position, $0.01^\circ$ and $0.04^\circ$ in extension for WCDA and KM2A, respectively, and 8\% and 6\% in flux for WCDA and KM2A, respectively.

\section{Multiwavelength Observations} \label{sec:mwl}

\subsection{Fermi-LAT Observations}

To investigate possible multiwavelength counterparts to \src, we analyzed Fermi-LAT data collected from August 4, 2008, to December 6, 2024.
The ROI is a $10^\circ \times 10^\circ$ square centered on the WCDA position, $(\mathrm{RA},\mathrm{Dec}) = (301.39^\circ,30.98^\circ)$.

\begingroup
\raggedright
We selected and fitted the data using \href{https://fermipy.readthedocs.io/en/latest/}{\texttt{Fermipy}} with the \href{https://fermi.gsfc.nasa.gov/ssc/data/analysis/scitools/data_preparation.html}{recommended selection criteria}: \texttt{zmax==90}, \texttt{evclass==128}, \texttt{evtype==3}, \texttt{DATA\_QUAL>0}, and \texttt{LAT\_CONFIG==1}.
\par\endgroup

Fermi-LAT has detected pulsed emission from \psr, predominantly below 10~GeV \citep{smith2023third}.
We therefore selected photons between 10~GeV and 1~TeV to search for extended GeV emission.

We performed a standard binned likelihood analysis using a source model based on the 4FGL catalog \citep{abdollahi2022incremental,ballet2023fermi}.
The model also includes Galactic and isotropic diffuse emission, represented by \texttt{gll\_iem\_v07.fits} and \texttt{iso\_P8R3\_SOURCE\_V3\_v1.txt}, respectively.
We replaced 4FGL~J2006.2$+$3102 with a source whose morphology was fixed to the WCDA measurements and whose power-law normalization and spectral index were free.
No significant extended emission was detected from the source.
We divided the data into four equal logarithmic energy bins and used the \texttt{sed} method to derive the flux upper limits shown in Figure~\ref{fig:spectrum}, fixing the spectral index at $-2$ when calculating the upper limits.


\subsection{X-Ray Observations}

Leptons that produce TeV photons through inverse Compton scattering are also expected to emit synchrotron radiation in the ambient magnetic field, potentially producing an X-ray counterpart.
As a possible example, \citet{niu2026possible} reported extended X-ray emission within a radius of approximately $0.2^\circ$ around PSR B0656+14 using eROSITA data and discussed its possible association with the pulsar's TeV halo.
We searched the \textit{Chandra}, \textit{XMM-Newton}, and \textit{Swift} source catalogs using \href{https://heasarc.gsfc.nasa.gov/cgi-bin/W3Browse/w3browse.pl/}{HEASARC Browse} but found no corresponding X-ray source.
Using \textit{Swift} observations, \citet{zheng2024finding} derived an X-ray flux upper limit of $9.0 \times 10^{-13}\,\mathrm{erg\,cm^{-2}\,s^{-1}}$ in the 0.3--10~keV band.
Because of the limited field of view, this upper limit applies to a smaller region than the TeV emission region.
We therefore do not include the X-ray data in the emission modeling discussed in Section~\ref{sec:discuss}.

\subsection{Gas survey} \label{subsec:gas}

To investigate a possible hadronic origin, we searched for molecular clouds near \src\ using CO survey data \citep{dame2001milky}.

\begin{figure*}[t]
    \centering
    \includegraphics[width=0.49\linewidth]{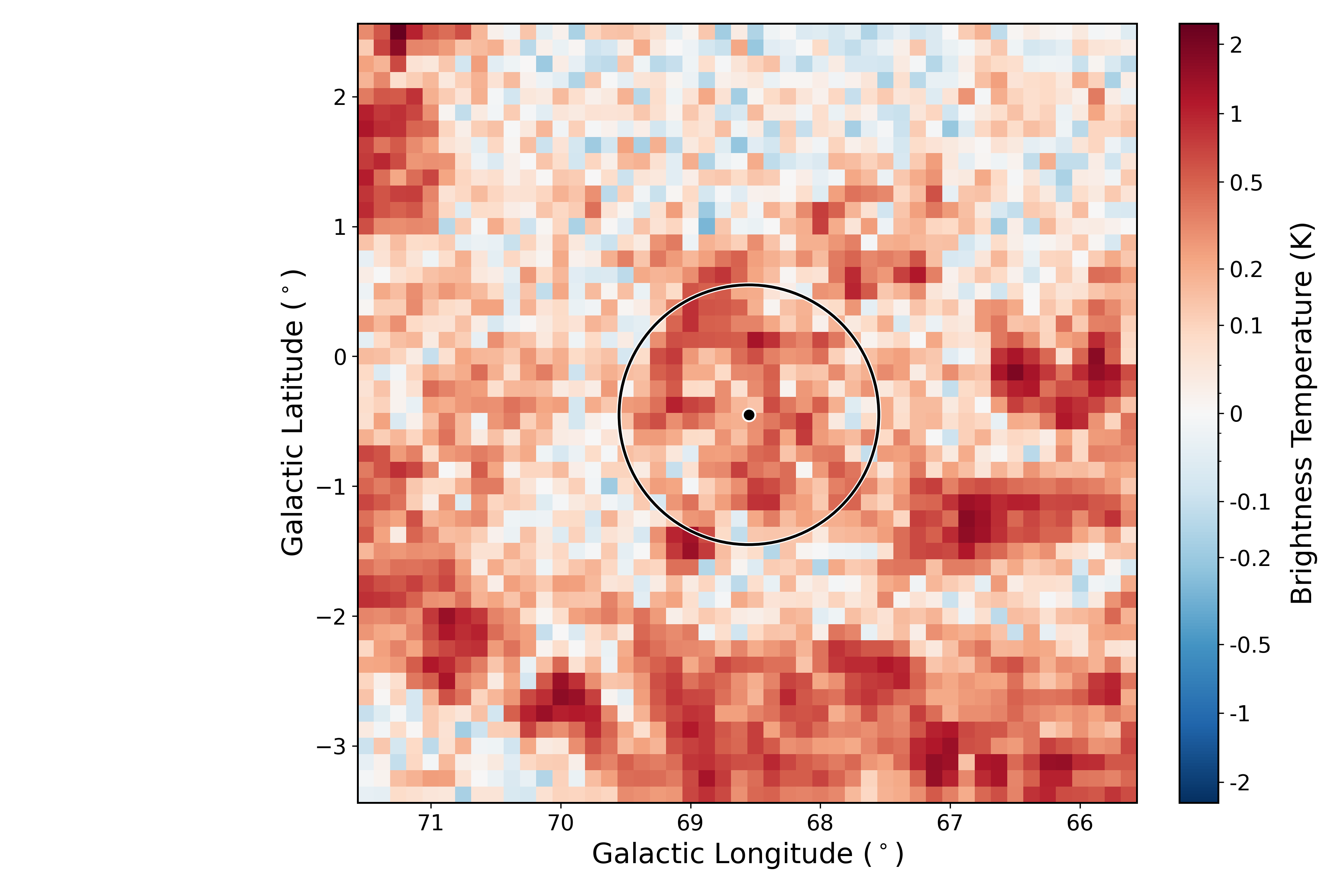}
    \includegraphics[width=0.49\linewidth]{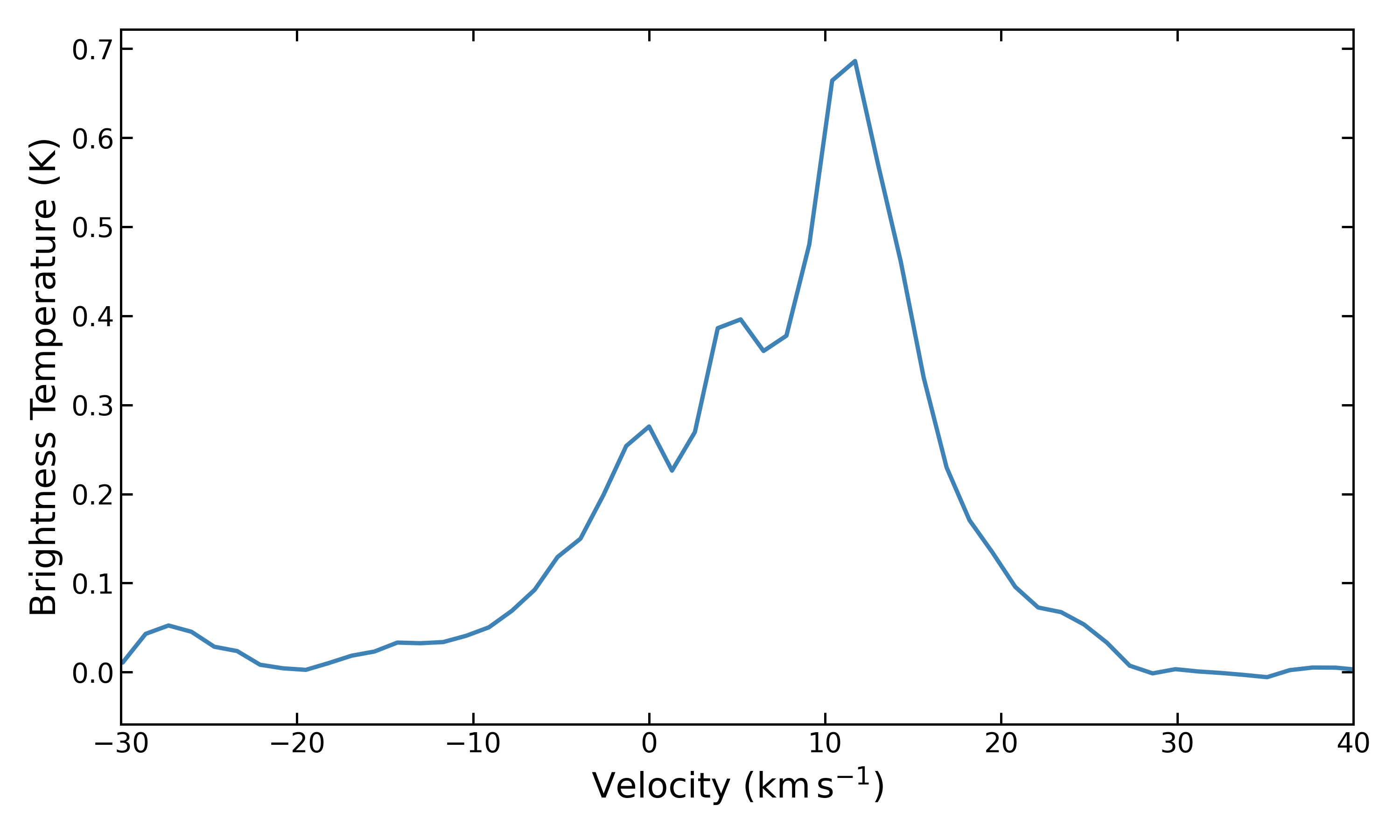}
\caption{CO distribution and velocity profile in the region of \src. Left: CO distribution integrated over 1.3--3.9~$\mathrm{km\,s^{-1}}$ in Galactic coordinates. The black marker marks the WCDA position, and the circle has a radius of $1^\circ$. Right: CO velocity profile integrated over the same circular region.}
    \label{fig:gas}
\end{figure*}

The right panel of Figure~\ref{fig:gas} shows the velocity profile integrated over a circular region of radius $1^\circ$ centered on the WCDA position.
Our multiwavelength search reveals no known hadronic accelerator associated with \src\ (Figure~\ref{fig:significance}); we therefore consider \psr\ as a possible accelerator in the hadronic scenario.
Using the \href{https://github.com/tvwenger/kd}{\texttt{kd}} package, we estimate a gas velocity of approximately $2\,\mathrm{km\,s^{-1}}$ at the pulsar distance of $d = 6.03\,\mathrm{kpc}$.
We adopt the gas distribution over the velocity interval 1.3--3.9~$\mathrm{km\,s^{-1}}$, shown in the left panel of Figure~\ref{fig:gas}.


The molecular hydrogen number density is estimated as

\begin{equation}
n_{\mathrm{H}_2} = \frac{X_{\mathrm{CO}} d^2 \int T\,\mathrm{d}\Omega\,\mathrm{d}v}{V},
\end{equation}

where $X_{\mathrm{CO}}$ is the CO-to-$\mathrm{H}_2$ conversion factor, for which we adopt $1.8 \times 10^{20}\,\mathrm{cm^{-2}\,(K\,km\,s^{-1})^{-1}}$ \citep{dame2001milky}, and $d = 6.03\,\mathrm{kpc}$ is the source distance.
The integral sums the brightness temperature $T$ over the selected solid angle and velocity interval.
Assuming a spherical volume, $V = 4\pi R^3/3$, with $R = d\theta$ for an angular radius $\theta = 1^\circ$ expressed in radians, we obtain a molecular hydrogen number density of approximately $0.48\,\mathrm{cm^{-3}}$.

\section{Discussion} \label{sec:discuss}

\subsection{Interpretation as a Pulsar Halo}

The spatial association of \src\ with \psr\ suggests a pulsar-powered origin, either as a PWN or as a pulsar halo.
A key distinction proposed by \citet{Giacinti2020} is whether the pulsar dominates the dynamics of the surrounding ISM.
A practical diagnostic is to compare the electron energy density in the emission region, $\epsilon_e$, with the typical ISM energy density, $\epsilon_{\mathrm{ISM}} \approx 0.1\,\mathrm{eV\,cm^{-3}}$.
A value of $\epsilon_e \ll \epsilon_{\mathrm{ISM}}$ favors a halo interpretation, whereas $\epsilon_e \gtrsim \epsilon_{\mathrm{ISM}}$ favors a PWN interpretation.
We estimate the energy density as $\epsilon_e = \dot{E}\tau_c/V$, where $V = 4\pi R^3/3$ and $R$ is the 68\% containment radius of the TeV emission.
The resulting value, $\epsilon_e \approx 0.03\,\mathrm{eV\,cm^{-3}}$, is below $\epsilon_{\mathrm{ISM}}$, favoring the halo interpretation.

\psr\ is a middle-aged pulsar with sufficient spin-down power to support a halo, consistent with the properties of other pulsars associated with halos.
Table~\ref{tab:pulsars} compares its main parameters with those of pulsars associated with previously identified halos \citep{Abeysekara2017,aharonian2021extended}.

\begin{figure*}[t]
    \centering
    \includegraphics[width=0.65\linewidth]{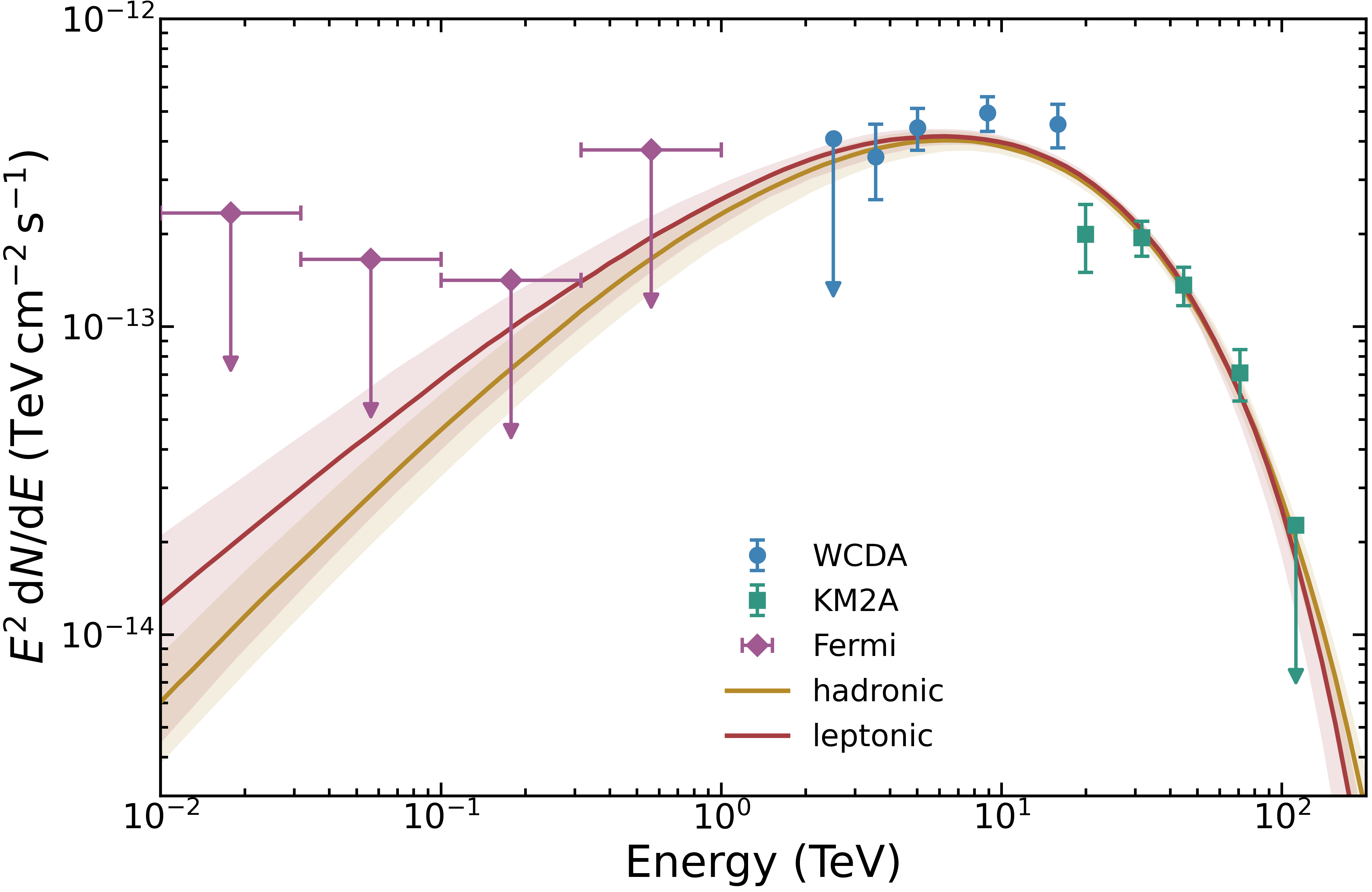}
\caption{\g\ spectra predicted by the leptonic (red) and hadronic (yellow) models; shaded regions show their $1\sigma$ confidence intervals. WCDA measurements are shown as blue circles, KM2A measurements as green squares, and Fermi-LAT upper limits as purple diamonds.}
    \label{fig:spectrum_theory}
\end{figure*}

We used \texttt{naima} \citep{zabalza2015naima} to model the leptonic emission from \src.
Electrons are assumed to produce TeV photons through inverse Compton scattering.
The interstellar radiation field (ISRF) is modeled with three components: the cosmic microwave background (CMB), with temperature $T = 2.7\,\mathrm{K}$ and energy density $w = 0.26\,\mathrm{eV\,cm^{-3}}$; an infrared component, with $T = 30\,\mathrm{K}$ and $w = 0.24\,\mathrm{eV\,cm^{-3}}$; and an optical component, with $T = 4700\,\mathrm{K}$ and $w = 0.4\,\mathrm{eV\,cm^{-3}}$.
The infrared and optical temperatures and energy densities are derived from graybody fits to the radiation fields provided by \citet{popescu2017radiation}.
The injected electron spectrum is described by a power law with a generalized exponential cutoff, $N_e(E) \propto E^{-\alpha}\exp[-(E/E_{\mathrm{cut}})^\beta]$, where $\alpha$ is the spectral index, $E_{\mathrm{cut}}$ is the cutoff energy, and $\beta$ controls the sharpness of the cutoff.
The best-fit parameters are $\alpha = 1.33^{+0.32}_{-0.55}$, $E_{\mathrm{cut}} = 25.1^{+20.8}_{-8.5}\,\mathrm{TeV}$, and $\beta = 0.91^{+0.19}_{-0.13}$, with a total electron energy of $(3.03^{+0.61}_{-0.76}) \times 10^{46}\,\mathrm{erg}$.
The red curve in Figure~\ref{fig:spectrum_theory} shows the resulting \g\ spectrum.

\begin{figure*}[t]
    \centering
    \includegraphics[width=0.65\linewidth]{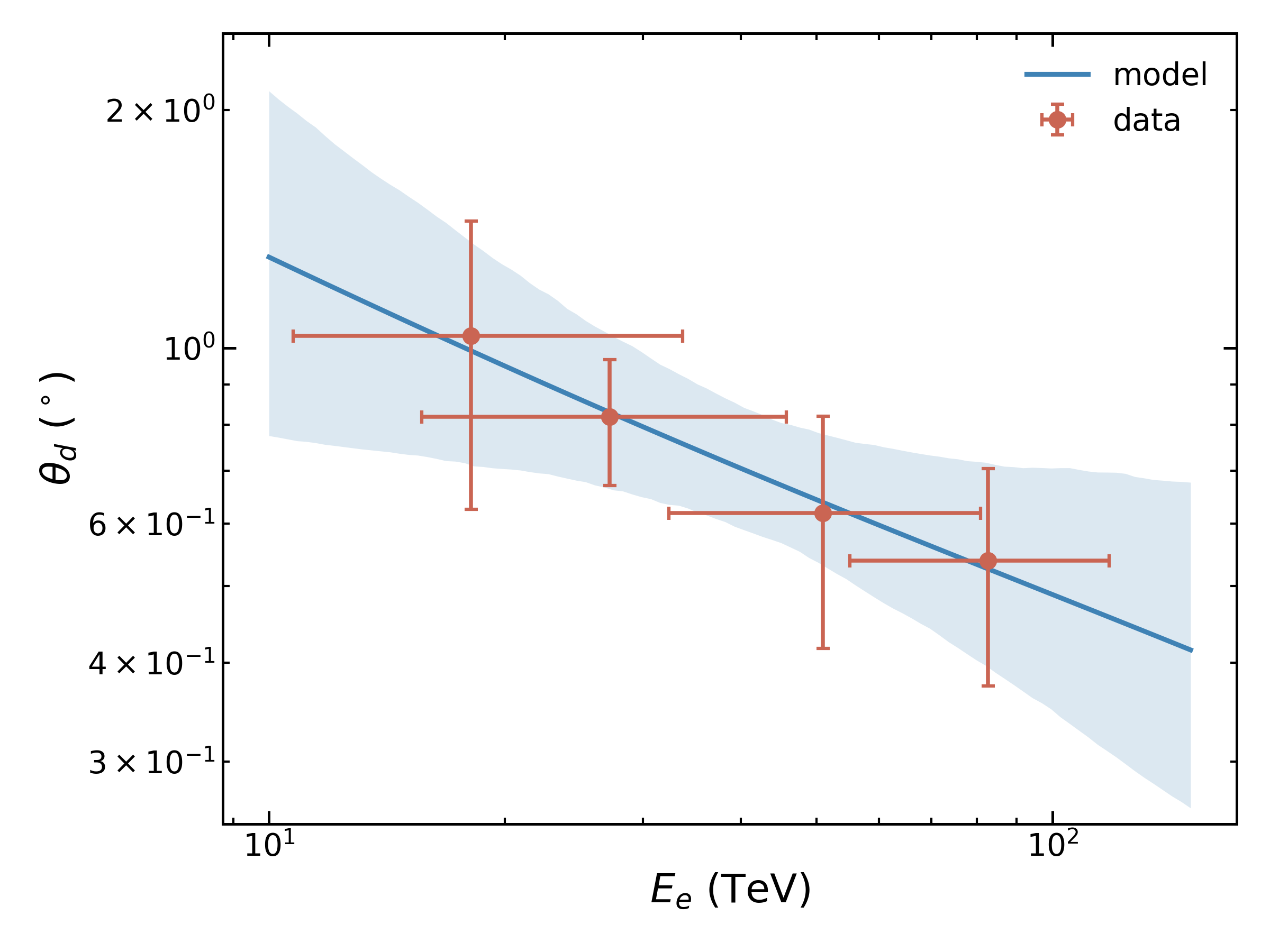}
\caption{Energy-dependent morphology of \src. Red points show the rebinned WCDA and KM2A measurements. Horizontal coordinates and error bars represent the median and the 16th--84th percentile interval of the corresponding electron-energy distributions. The blue curve and shaded region indicate the best-fit diffusion model and its $1\sigma$ confidence interval.}
    \label{fig:thetad_e}
\end{figure*}

The energy-dependent extent of a pulsar halo provides a probe of diffusion in its environment.
We used a simplified model \citep{Abeysekara2017} to investigate the energy dependence of the diffusion coefficient around \src.
We assumed $D = D_0[E_e/(100\,\mathrm{TeV})]^\delta$, where $E_e$ is the electron energy, $D_0$ is the diffusion coefficient at 100~TeV, and $\delta$ is the energy-dependence index.
The WCDA and KM2A data were rebinned to balance the number of data points against their statistical uncertainties, as illustrated by the red points in Figure~\ref{fig:thetad_e}.
Different electron injection spectra produce different distributions of electron energies contributing at a given photon energy, affecting the measurement of $\delta$ \citep{guo2024impact}.
We therefore used the electron spectrum obtained from the \texttt{naima} fit to estimate the representative electron energy and its uncertainty for each data point.
First, we constructed a radiative transfer matrix connecting electron and photon energies.
We then reweighted and projected the matrix using the photon-energy distribution in each WCDA and KM2A analysis bin.
This procedure yields the corresponding electron-energy distribution for each bin.
The median of the resulting electron-energy distribution is used as the horizontal coordinate, and the 16th and 84th percentiles define the horizontal uncertainty interval.
This treatment is approximate: representing each bin by its median electron energy and using the 16th--84th percentile interval as an energy uncertainty do not provide a rigorous statistical description.
In particular, the measured $\theta_d$ is an effective angular scale arising from the combined emission of an electron-energy distribution, rather than the diffusion scale at a single electron energy.
The inferred $D_0$ and $\delta$ should therefore be interpreted within this approximation.
The fit yields $D_0 = (2.0^{+1.8}_{-0.9}) \times 10^{28}\,\mathrm{cm^2\,s^{-1}}$ and $\delta = 0.00 \pm 0.55$, consistent with no significant energy dependence.

The diffusion coefficient inferred for this candidate is higher than those of previously studied pulsar halos but remains substantially below typical Galactic propagation values \citep{yuan2017propagation}.
This estimate is sensitive to the assumed source distance $d$, since $D \propto d^2$.
The dispersion-measure distance of \psr\ is larger than those of the other pulsars listed in Table~\ref{tab:pulsars}, but it is subject to substantial uncertainty \citep{Yao2017}.
A more precise distance measurement would therefore improve the diffusion constraint.


Another feature of \src\ is the offset between the centroid of its TeV emission and the pulsar position.
The WCDA centroid is offset by $0.17^\circ$, corresponding to 17.7~pc at a distance of 6.03~kpc, whereas the KM2A centroid is offset by $0.11^\circ$, corresponding to 11.3~pc.
Asymmetric CR diffusion has been proposed as an explanation for such offsets \citep{Bao2024}.
Pulsar proper motion and inhomogeneities in the ISM may also contribute \citep{Tsirou2019}.
The lack of a proper-motion measurement for \psr\ and the limited angular resolution of LHAASO make it difficult to distinguish these possibilities.

\begin{table*}[t]
\centering
\small
\setlength{\tabcolsep}{5pt}
\begin{tabular}{@{}lcccccc@{}}
\hline\hline
Pulsar & $P$ & $\dot{P}$ & $L_{\mathrm{sd}}$ & $\tau_c$ & $d$ & $L_{\mathrm{sd}}/d^2$ \\
 & (s) & ($10^{-14}\,\mathrm{s\,s^{-1}}$) & ($10^{34}\,\mathrm{erg\,s^{-1}}$) & (kyr) & (kpc) & ($10^{35}\,\mathrm{erg\,s^{-1}\,kpc^{-2}}$) \\
\hline
J2006$+$3102 & 0.164 & 2.487 & 22 & 104.3 & 6.02 & 0.06 \\
J0622$+$3749 & 0.333 & 2.542 & 2.7 & 207.8 & 1.60 & 0.11 \\
Geminga & 0.237 & 1.098 & 3.3 & 342.0 & 0.25 & 5.28 \\
Monogem & 0.385 & 5.499 & 3.8 & 110.0 & 0.29 & 4.52 \\
\hline
\end{tabular}
\caption{Properties of \psr\ compared with those of other pulsars associated with halos. Here, $P$ is the rotation period, $\dot{P}$ is its time derivative, $L_{\mathrm{sd}}$ is the spin-down power, $\tau_c$ is the characteristic age, and $d$ is the distance. The J0622$+$3749 spin-down power and distance are taken from \citet{aharonian2021extended}; the final-column value is calculated from these inputs.}
\label{tab:pulsars}
\end{table*}

\subsection{Hadronic Scenario}

In the alternative hadronic scenario, a proton accelerator, assumed here to be \psr, injects protons into the ISM.
These protons collide with ambient hydrogen and produce \gs.

We also modeled this process with \texttt{naima}, assuming an injected proton spectrum described by a power law with a generalized exponential cutoff, $N_p(E) \propto E^{-\alpha}\exp(-E/E_{\mathrm{cut}})^\beta$, and a molecular hydrogen density of $0.48\,\mathrm{cm^{-3}}$ (Section~\ref{subsec:gas}).
The best-fit parameters are $\alpha = 0.36^{+0.55}_{-0.40}$, $E_{\mathrm{cut}} = 37^{+19}_{-24}\,\mathrm{TeV}$, and $\beta = 0.84^{+0.15}_{-0.12}$, with a total proton energy of $(2.97^{+0.38}_{-0.29}) \times 10^{49}\,\mathrm{erg}$.
The yellow curve in Figure~\ref{fig:spectrum_theory} shows the predicted \g\ spectrum.
Although the hadronic and leptonic models yield similar \g\ spectra, the hadronic model requires an exceptionally hard proton spectrum, calling its physical plausibility into question.
Moreover, there is no decisive evidence that pulsars efficiently accelerate hadrons.
We therefore favor a leptonic interpretation of \src.



\section{Conclusion} \label{sec:conclu}

Using more than three years of WCDA and KM2A data, we have characterized the extended \g\ source \src.
The source is detected with TS exceeding 130, corresponding to a statistical significance greater than $10\sigma$.
A joint WCDA--KM2A fit describes its spectrum with a cutoff power-law model, with a normalization parameter of $(5.83 \pm 0.78) \times 10^{-15}\,\mathrm{cm^{-2}\,s^{-1}\,TeV^{-1}}$ at $E_0 = 10\,\mathrm{TeV}$, a spectral index of $1.78 \pm 0.14$, and a cutoff energy of $E_b = 25.7 \pm 4.1\,\mathrm{TeV}$.
Gaussian morphological fits yield angular widths of $0.307^\circ$ and $0.171^\circ$ for WCDA and KM2A, respectively.
The multiwavelength analysis reveals no extended GeV counterpart or X-ray counterpart.

Spectral modeling favors a leptonic rather than a hadronic origin for \src.
Several properties support its interpretation as a pulsar halo candidate powered by \psr: the TeV emission is spatially associated with a middle-aged, energetic \g\ pulsar; no other known object capable of powering the TeV emission is identified nearby; and the estimated electron energy density is below the typical ISM energy density, favoring a halo over a compact PWN.
The source also differs from previously identified halos in several respects.
At the assumed distance of approximately 6~kpc, its physical extent implies a diffusion coefficient approximately ten times larger than those of other pulsar halos.
However, the dispersion-measure distance is subject to substantial uncertainty.
The offset of order 10~pc between the TeV emission centroid and the pulsar may be related to asymmetric diffusion or pulsar proper motion.

As the sensitivity of TeV \g\ observatories improves, the sample of pulsar halos continues to grow.
Apart from Geminga and Monogem, most identified halos have relatively compact angular sizes ($\gtrsim 0.1^\circ$), making detailed morphological studies difficult with the angular resolution of existing extensive air shower (EAS) arrays.
Next-generation imaging atmospheric Cherenkov telescope arrays, such as the Cherenkov Telescope Array Observatory (CTAO) \citep{2019scta.book.....C} and the Large Array of imaging atmospheric Cherenkov Telescopes (LACT) \citep{2025ChPhC..49c5001Z}, are expected to achieve angular resolutions better than $0.1^\circ$ and enable more detailed studies of pulsar halo structure.


\section{Acknowledgments}
We thank the staff of the National Facility for LHAASO (CSTR: \href{https://cstr.cn/31117.02.LHAASO}{31117.02.LHAASO}) for their year-round work at the LHAASO site, more than 4400~m above sea level, maintaining the detectors, water recycling system, electricity supply, and other components of the experiment.
We are grateful to the Chengdu Management Committee of Tianfu New Area for its continued financial support for research with LHAASO data.
We acknowledge the computing and data services provided by the National High Energy Physics Data Center.
This work is supported by the National Natural Science Foundation of China (grant Nos.\ 12393853, 12393851, 12393852, 12393854, 12205314, 12105301, 12305120, 12261160362, 12105294, U1931201, 12375107, and 12173039); the Department of Science and Technology of Sichuan Province, China (grant No.\ 24NSFSC2319); the Project for Young Scientists in Basic Research of the Chinese Academy of Sciences (grant No.\ YSBR-061); and, in Thailand, the National Science and Technology Development Agency and the National Research Council of Thailand through the High-Potential Research Team Grant Program (grant No.\ N42A650868).


\clearpage
\bibliography{sample631}
\bibliographystyle{aasjournal}

\end{document}

%% file: authorlist.tex
\author{Zhen Cao}
\affiliation{State Key Laboratory of Particle Astrophysics \& Experimental Physics Division \& Computing Center, Institute of High Energy Physics, Chinese Academy of Sciences, 100049 Beijing, China}
\affiliation{University of Chinese Academy of Sciences, 100049 Beijing, China}
\affiliation{Tianfu Cosmic Ray Research Center, 610000 Chengdu, Sichuan,  China}
 
\author{F. Aharonian}
\affiliation{Tianfu Cosmic Ray Research Center, 610000 Chengdu, Sichuan,  China}
\affiliation{University of Science and Technology of China, 230026 Hefei, Anhui, China}
\affiliation{Yerevan State University, 1 Alek Manukyan Street, Yerevan 0025, Armenia }
\affiliation{Max-Planck-Institut for Nuclear Physics, P.O. Box 103980, 69029  Heidelberg, Germany}
 
\author{Y.X. Bai}
\affiliation{State Key Laboratory of Particle Astrophysics \& Experimental Physics Division \& Computing Center, Institute of High Energy Physics, Chinese Academy of Sciences, 100049 Beijing, China}
\affiliation{Tianfu Cosmic Ray Research Center, 610000 Chengdu, Sichuan,  China}
 
\author{Y.W. Bao}
\affiliation{Tsung-Dao Lee Institute \& School of Physics and Astronomy, Shanghai Jiao Tong University, 200240 Shanghai, China}
 
\author{D. Bastieri}
\affiliation{Center for Astrophysics, Guangzhou University, 510006 Guangzhou, Guangdong, China}
 
\author{X.J. Bi}
\affiliation{State Key Laboratory of Particle Astrophysics \& Experimental Physics Division \& Computing Center, Institute of High Energy Physics, Chinese Academy of Sciences, 100049 Beijing, China}
\affiliation{University of Chinese Academy of Sciences, 100049 Beijing, China}
\affiliation{Tianfu Cosmic Ray Research Center, 610000 Chengdu, Sichuan,  China}
 
\author{Y.J. Bi}
\affiliation{State Key Laboratory of Particle Astrophysics \& Experimental Physics Division \& Computing Center, Institute of High Energy Physics, Chinese Academy of Sciences, 100049 Beijing, China}
\affiliation{Tianfu Cosmic Ray Research Center, 610000 Chengdu, Sichuan,  China}
 
\author{W. Bian}
\affiliation{Tsung-Dao Lee Institute \& School of Physics and Astronomy, Shanghai Jiao Tong University, 200240 Shanghai, China}
 
\author{J. Blunier}
\affiliation{APC, Universit'e Paris Cit'e, CNRS/IN2P3, CEA/IRFU, Observatoire de Paris, 119 75205 Paris, France}
 
\author{A.V. Butkevich}
\affiliation{Institute for Nuclear Research of Russian Academy of Sciences, 117312 Moscow, Russia}
 
% ...
\collaboration{500}{The LHAASO Collaboration}
\noaffiliation

\correspondingauthor{H. Zhang, H. Zhou, Y. Luo, Z.W. Ou}

\email{zzj437@sjtu.edu.cn, hao\_zhou@sjtu.edu.cn, yu\_luo@sjtu.edu.cn, ziwei@sjtu.edu.cn}

%% file: sample631.bib
@ARTICLE{Cao2024,
       author = {{Cao}, Zhen and {Aharonian}, F. and {An}, Q. and {Axikegu} and {Bai}, Y.~X. and {Bao}, Y.~W. and {Bastieri}, D. and {Bi}, X.~J. and {Bi}, Y.~J. and {Cai}, J.~T. and {Cao}, Q. and {Cao}, W.~Y. and {Cao}, Zhe and {Chang}, J. and {Chang}, J.~F. and {Chen}, A.~M. and {Chen}, E.~S. and {Chen}, Liang and {Chen}, Lin and {Chen}, Long and {Chen}, M.~J. and {Chen}, M.~L. and {Chen}, Q.~H. and {Chen}, S.~H. and {Chen}, S.~Z. and {Chen}, T.~L. and {Chen}, Y. and {Cheng}, N. and {Cheng}, Y.~D. and {Cui}, M.~Y. and {Cui}, S.~W. and {Cui}, X.~H. and {Cui}, Y.~D. and {Dai}, B.~Z. and {Dai}, H.~L. and {Dai}, Z.~G. and {Danzengluobu} and {Della Volpe}, D. and {Dong}, X.~Q. and {Duan}, K.~K. and {Fan}, J.~H. and {Fan}, Y.~Z. and {Fang}, J. and {Fang}, K. and {Feng}, C.~F. and {Feng}, L. and {Feng}, S.~H. and {Feng}, X.~T. and {Feng}, Y.~L. and {Gabici}, S. and {Gao}, B. and {Gao}, C.~D. and {Gao}, L.~Q. and {Gao}, Q. and {Gao}, W. and {Gao}, W.~K. and {Ge}, M.~M. and {Geng}, L.~S. and {Giacinti}, G. and {Gong}, G.~H. and {Gou}, Q.~B. and {Gu}, M.~H. and {Guo}, F.~L. and {Guo}, X.~L. and {Guo}, Y.~Q. and {Guo}, Y.~Y. and {Han}, Y.~A. and {He}, H.~H. and {He}, H.~N. and {He}, J.~Y. and {He}, X.~B. and {He}, Y. and {Heller}, M. and {Hor}, Y.~K. and {Hou}, B.~W. and {Hou}, C. and {Hou}, X. and {Hu}, H.~B. and {Hu}, Q. and {Hu}, S.~C. and {Huang}, D.~H. and {Huang}, T.~Q. and {Huang}, W.~J. and {Huang}, X.~T. and {Huang}, X.~Y. and {Huang}, Y. and {Huang}, Z.~C. and {Ji}, X.~L. and {Jia}, H.~Y. and {Jia}, K. and {Jiang}, K. and {Jiang}, X.~W. and {Jiang}, Z.~J. and {Jin}, M. and {Kang}, M.~M. and {Ke}, T. and {Kuleshov}, D. and {Kurinov}, K. and {Li}, B.~B. and {Li}, Cheng and {Li}, Cong and {Li}, D. and {Li}, F. and {Li}, H.~B. and {Li}, H.~C. and {Li}, H.~Y. and {Li}, J. and {Li}, Jian and {Li}, Jie and {Li}, K. and {Li}, W.~L. and {Li}, W.~L. and {Li}, X.~R. and {Li}, Xin and {Li}, Y.~Z. and {Li}, Zhe and {Li}, Zhuo and {Liang}, E.~W. and {Liang}, Y.~F. and {Lin}, S.~J. and {Liu}, B. and {Liu}, C. and {Liu}, D. and {Liu}, H. and {Liu}, H.~D. and {Liu}, J. and {Liu}, J.~L. and {Liu}, J.~Y. and {Liu}, M.~Y. and {Liu}, R.~Y. and {Liu}, S.~M. and {Liu}, W. and {Liu}, Y. and {Liu}, Y.~N. and {Lu}, R. and {Luo}, Q. and {Lv}, H.~K. and {Ma}, B.~Q. and {Ma}, L.~L. and {Ma}, X.~H. and {Mao}, J.~R. and {Min}, Z. and {Mitthumsiri}, W. and {Mu}, H.~J. and {Nan}, Y.~C. and {Neronov}, A. and {Ou}, Z.~W. and {Pang}, B.~Y. and {Pattarakijwanich}, P. and {Pei}, Z.~Y. and {Qi}, M.~Y. and {Qi}, Y.~Q. and {Qiao}, B.~Q. and {Qin}, J.~J. and {Ruffolo}, D. and {S{\'a}iz}, A. and {Semikoz}, D. and {Shao}, C.~Y. and {Shao}, L. and {Shchegolev}, O. and {Sheng}, X.~D. and {Shu}, F.~W. and {Song}, H.~C. and {Stenkin}, Yu. V. and {Stepanov}, V. and {Su}, Y. and {Sun}, Q.~N. and {Sun}, X.~N. and {Sun}, Z.~B. and {Tam}, P.~H.~T. and {Tang}, Q.~W. and {Tang}, Z.~B. and {Tian}, W.~W. and {Wang}, C. and {Wang}, C.~B. and {Wang}, G.~W. and {Wang}, H.~G. and {Wang}, H.~H. and {Wang}, J.~C. and {Wang}, K. and {Wang}, L.~P. and {Wang}, L.~Y. and {Wang}, P.~H. and {Wang}, R. and {Wang}, W. and {Wang}, X.~G. and {Wang}, X.~Y. and {Wang}, Y. and {Wang}, Y.~D. and {Wang}, Y.~J. and {Wang}, Z.~H. and {Wang}, Z.~X. and {Wang}, Zhen and {Wang}, Zheng and {Wei}, D.~M. and {Wei}, J.~J. and {Wei}, Y.~J. and {Wen}, T. and {Wu}, C.~Y. and {Wu}, H.~R.},
        title = "{The First LHAASO Catalog of Gamma-Ray Sources}",
      journal = {\apjs},
         year = 2024,
        month = mar,
       volume = {271},
       number = {1},
          eid = {25},
        pages = {25},
          doi = {10.3847/1538-4365/acfd29},
archivePrefix = {arXiv},
       eprint = {2305.17030},
 primaryClass = {astro-ph.HE},
       adsurl = {https://ui.adsabs.harvard.edu/abs/2024ApJS..271...25C}
}

@ARTICLE{Sudoh2021,
       author = {{Sudoh}, Takahiro and {Linden}, Tim and {Hooper}, Dan},
        title = "{The Highest Energy HAWC Sources are Likely Leptonic and Powered by Pulsars}",
      journal = {\jcap},
         year = 2021,
        month = aug,
       volume = {2021},
       number = {8},
          eid = {010},
        pages = {010},
          doi = {10.1088/1475-7516/2021/08/010},
archivePrefix = {arXiv},
       eprint = {2101.11026},
 primaryClass = {astro-ph.HE},
       adsurl = {https://ui.adsabs.harvard.edu/abs/2021JCAP...08..010S}
}

@ARTICLE{Giacinti2020,
       author = {{Giacinti}, G. and {Mitchell}, A.~M.~W. and {L{\'o}pez-Coto}, R. and {Joshi}, V. and {Parsons}, R.~D. and {Hinton}, J.~A.},
        title = "{Halo fraction in TeV-bright pulsar wind nebulae}",
      journal = {\aap},
         year = 2020,
        month = apr,
       volume = {636},
          eid = {A113},
        pages = {A113},
          doi = {10.1051/0004-6361/201936505},
archivePrefix = {arXiv},
       eprint = {1907.12121},
 primaryClass = {astro-ph.HE},
       adsurl = {https://ui.adsabs.harvard.edu/abs/2020A&A...636A.113G}
}

@ARTICLE{Abdollahi2020,
       author = {{Abdollahi}, S. and {Acero}, F. and {Ackermann}, M. and {Ajello}, M. and {Atwood}, W.~B. and {Axelsson}, M. and {Baldini}, L. and {Ballet}, J. and {Barbiellini}, G. and {Bastieri}, D. and {Becerra Gonzalez}, J. and {Bellazzini}, R. and {Berretta}, A. and {Bissaldi}, E. and {Blandford}, R.~D. and {Bloom}, E.~D. and {Bonino}, R. and {Bottacini}, E. and {Brandt}, T.~J. and {Bregeon}, J. and {Bruel}, P. and {Buehler}, R. and {Burnett}, T.~H. and {Buson}, S. and {Cameron}, R.~A. and {Caputo}, R. and {Caraveo}, P.~A. and {Casandjian}, J.~M. and {Castro}, D. and {Cavazzuti}, E. and {Charles}, E. and {Chaty}, S. and {Chen}, S. and {Cheung}, C.~C. and {Chiaro}, G. and {Ciprini}, S. and {Cohen-Tanugi}, J. and {Cominsky}, L.~R. and {Coronado-Bl{\'a}zquez}, J. and {Costantin}, D. and {Cuoco}, A. and {Cutini}, S. and {D'Ammando}, F. and {DeKlotz}, M. and {de la Torre Luque}, P. and {de Palma}, F. and {Desai}, A. and {Digel}, S.~W. and {Di Lalla}, N. and {Di Mauro}, M. and {Di Venere}, L. and {Dom{\'\i}nguez}, A. and {Dumora}, D. and {Fana Dirirsa}, F. and {Fegan}, S.~J. and {Ferrara}, E.~C. and {Franckowiak}, A. and {Fukazawa}, Y. and {Funk}, S. and {Fusco}, P. and {Gargano}, F. and {Gasparrini}, D. and {Giglietto}, N. and {Giommi}, P. and {Giordano}, F. and {Giroletti}, M. and {Glanzman}, T. and {Green}, D. and {Grenier}, I.~A. and {Griffin}, S. and {Grondin}, M. -H. and {Grove}, J.~E. and {Guiriec}, S. and {Harding}, A.~K. and {Hayashi}, K. and {Hays}, E. and {Hewitt}, J.~W. and {Horan}, D. and {J{\'o}hannesson}, G. and {Johnson}, T.~J. and {Kamae}, T. and {Kerr}, M. and {Kocevski}, D. and {Kovac'evic'}, M. and {Kuss}, M. and {Landriu}, D. and {Larsson}, S. and {Latronico}, L. and {Lemoine-Goumard}, M. and {Li}, J. and {Liodakis}, I. and {Longo}, F. and {Loparco}, F. and {Lott}, B. and {Lovellette}, M.~N. and {Lubrano}, P. and {Madejski}, G.~M. and {Maldera}, S. and {Malyshev}, D. and {Manfreda}, A. and {Marchesini}, E.~J. and {Marcotulli}, L. and {Mart{\'\i}-Devesa}, G. and {Martin}, P. and {Massaro}, F. and {Mazziotta}, M.~N. and {McEnery}, J.~E. and {Mereu}, I. and {Meyer}, M. and {Michelson}, P.~F. and {Mirabal}, N. and {Mizuno}, T. and {Monzani}, M.~E. and {Morselli}, A. and {Moskalenko}, I.~V. and {Negro}, M. and {Nuss}, E. and {Ojha}, R. and {Omodei}, N. and {Orienti}, M. and {Orlando}, E. and {Ormes}, J.~F. and {Palatiello}, M. and {Paliya}, V.~S. and {Paneque}, D. and {Pei}, Z. and {Pe{\~n}a-Herazo}, H. and {Perkins}, J.~S. and {Persic}, M. and {Pesce-Rollins}, M. and {Petrosian}, V. and {Petrov}, L. and {Piron}, F. and {Poon}, H. and {Porter}, T.~A. and {Principe}, G. and {Rain{\`o}}, S. and {Rando}, R. and {Razzano}, M. and {Razzaque}, S. and {Reimer}, A. and {Reimer}, O. and {Remy}, Q. and {Reposeur}, T. and {Romani}, R.~W. and {Saz Parkinson}, P.~M. and {Schinzel}, F.~K. and {Serini}, D. and {Sgr{\`o}}, C. and {Siskind}, E.~J. and {Smith}, D.~A. and {Spandre}, G. and {Spinelli}, P. and {Strong}, A.~W. and {Suson}, D.~J. and {Tajima}, H. and {Takahashi}, M.~N. and {Tak}, D. and {Thayer}, J.~B. and {Thompson}, D.~J. and {Tibaldo}, L. and {Torres}, D.~F. and {Torresi}, E. and {Valverde}, J. and {Van Klaveren}, B. and {van Zyl}, P. and {Wood}, K. and {Yassine}, M. and {Zaharijas}, G.},
        title = "{Fermi Large Area Telescope Fourth Source Catalog}",
      journal = {\apjs},
         year = 2020,
        month = mar,
       volume = {247},
       number = {1},
          eid = {33},
        pages = {33},
          doi = {10.3847/1538-4365/ab6bcb},
archivePrefix = {arXiv},
       eprint = {1902.10045},
 primaryClass = {astro-ph.HE},
       adsurl = {https://ui.adsabs.harvard.edu/abs/2020ApJS..247...33A}
}

@ARTICLE{Albert2020,
       author = {{Albert}, A. and {Alfaro}, R. and {Alvarez}, C. and {Camacho}, J.~R. Angeles and {Arteaga-Vel{\'a}zquez}, J.~C. and {Arunbabu}, K.~P. and {Avila Rojas}, D. and {Ayala Solares}, H.~A. and {Baghmanyan}, V. and {Belmont-Moreno}, E. and {BenZvi}, S.~Y. and {Brisbois}, C. and {Caballero-Mora}, K.~S. and {Capistr{\'a}n}, T. and {Carrami{\~n}ana}, A. and {Casanova}, S. and {Cotti}, U. and {Couti{\~n}o de Le{\'o}n}, S. and {De la Fuente}, E. and {Diaz Hernandez}, R. and {Diaz-Cruz}, L. and {Dingus}, B.~L. and {DuVernois}, M.~A. and {Durocher}, M. and {D{\'\i}az-V{\'e}lez}, J.~C. and {Ellsworth}, R.~W. and {Engel}, K. and {Espinoza}, C. and {Fan}, K.~L. and {Fang}, K. and {Alonso}, M. Fern{\'a}ndez and {Fleischhack}, H. and {Fraija}, N. and {Galv{\'a}n-G{\'a}mez}, A. and {Garcia}, D. and {Garc{\'\i}a-Gonz{\'a}lez}, J.~A. and {Garfias}, F. and {Giacinti}, G. and {Gonz{\'a}lez}, M.~M. and {Goodman}, J.~A. and {Harding}, J.~P. and {Hernandez}, S. and {Hinton}, J. and {Hona}, B. and {Huang}, D. and {Hueyotl-Zahuantitla}, F. and {H{\"u}ntemeyer}, P. and {Iriarte}, A. and {Jardin-Blicq}, A. and {Joshi}, V. and {Kieda}, D. and {Lara}, A. and {Lee}, W.~H. and {Le{\'o}n Vargas}, H. and {Linnemann}, J.~T. and {Longinotti}, A.~L. and {Luis-Raya}, G. and {Lundeen}, J. and {L{\'o}pez-Coto}, R. and {Malone}, K. and {Marandon}, V. and {Martinez}, O. and {Martinez-Castellanos}, I. and {Mart{\'\i}nez-Castro}, J. and {Matthews}, J.~A. and {Miranda-Romagnoli}, P. and {Morales-Soto}, J.~A. and {Moreno}, E. and {Mostaf{\'a}}, M. and {Nayerhoda}, A. and {Nellen}, L. and {Newbold}, M. and {Nisa}, M.~U. and {Noriega-Papaqui}, R. and {Olivera-Nieto}, L. and {Omodei}, N. and {Peisker}, A. and {P{\'e}rez Araujo}, Y. and {P{\'e}rez-P{\'e}rez}, E.~G. and {Ren}, Z. and {Rho}, C.~D. and {Rivi{\`e}re}, C. and {Rosa-Gonz{\'a}lez}, D. and {Ruiz-Velasco}, E. and {Salazar}, H. and {Salesa Greus}, F. and {Sandoval}, A. and {Schneider}, M. and {Schoorlemmer}, H. and {Serna}, F. and {Sinnis}, G. and {Smith}, A.~J. and {Springer}, R.~W. and {Surajbali}, P. and {Tollefson}, K. and {Torres}, I. and {Torres-Escobedo}, R. and {Ukwatta}, T.~N. and {Ure{\~n}a-Mena}, F. and {Weisgarber}, T. and {Werner}, F. and {Willox}, E. and {Zepeda}, A. and {Zhou}, H. and {de Le{\'o}n}, C. and {{\'A}lvarez}, J.~D. and {HAWC Collaboration}},
        title = "{3HWC: The Third HAWC Catalog of Very-high-energy Gamma-Ray Sources}",
      journal = {\apj},
         year = 2020,
        month = dec,
       volume = {905},
       number = {1},
          eid = {76},
        pages = {76},
          doi = {10.3847/1538-4357/abc2d8},
archivePrefix = {arXiv},
       eprint = {2007.08582},
 primaryClass = {astro-ph.HE},
       adsurl = {https://ui.adsabs.harvard.edu/abs/2020ApJ...905...76A}
}

@INPROCEEDINGS{Tsirou2019,
       author = {{Tsirou}, M. and {Meliani}, Z. and {Gallant}, Y.},
        title = "{Study of Middle-aged Pulsar Wind Nebulae Showing Large Offsets Between their Pulsar and their VHE Gamma-ray Emission}",
    booktitle = {36th International Cosmic Ray Conference (ICRC2019)},
         year = 2019,
       series = {International Cosmic Ray Conference},
       volume = {36},
        month = jul,
          eid = {809},
        pages = {809},
          doi = {10.22323/1.358.0809},
       adsurl = {https://ui.adsabs.harvard.edu/abs/2019ICRC...36..809T}
}

@ARTICLE{Bao2024,
       author = {{Bao}, Yiwei and {Giacinti}, Gwenael and {Liu}, Ruo-Yu and {Zhang}, Hai-Ming and {Chen}, Yang},
        title = "{Mirages and Large TeV Halo-Pulsar Offsets from Cosmic Ray Propagation}",
      journal = {arXiv e-prints},
         year = 2024,
        month = jul,
          eid = {arXiv:2407.02478},
        pages = {arXiv:2407.02478},
          doi = {10.48550/arXiv.2407.02478},
archivePrefix = {arXiv},
       eprint = {2407.02478},
 primaryClass = {astro-ph.HE},
       adsurl = {https://ui.adsabs.harvard.edu/abs/2024arXiv240702478B}
}

@ARTICLE{Smith2023,
       author = {{Smith}, D.~A. and {Abdollahi}, S. and {Ajello}, M. and {Bailes}, M. and {Baldini}, L. and {Ballet}, J. and {Baring}, M.~G. and {Bassa}, C. and {Gonzalez}, J. Becerra and {Bellazzini}, R. and {Berretta}, A. and {Bhattacharyya}, B. and {Bissaldi}, E. and {Bonino}, R. and {Bottacini}, E. and {Bregeon}, J. and {Bruel}, P. and {Burgay}, M. and {Burnett}, T.~H. and {Cameron}, R.~A. and {Camilo}, F. and {Caputo}, R. and {Caraveo}, P.~A. and {Cavazzuti}, E. and {Chiaro}, G. and {Ciprini}, S. and {Clark}, C.~J. and {Cognard}, I. and {Corongiu}, A. and {Orestano}, P. Cristarella and {Crnogorcevic}, M. and {Cuoco}, A. and {Cutini}, S. and {D'Ammando}, F. and {de Angelis}, A. and {DeCesar}, M.~E. and {De Gaetano}, S. and {de Menezes}, R. and {Deneva}, J. and {de Palma}, F. and {Di Lalla}, N. and {Dirirsa}, F. and {Di Venere}, L. and {Dom{\'\i}nguez}, A. and {Dumora}, D. and {Fegan}, S.~J. and {Ferrara}, E.~C. and {Fiori}, A. and {Fleischhack}, H. and {Flynn}, C. and {Franckowiak}, A. and {Freire}, P.~C.~C. and {Fukazawa}, Y. and {Fusco}, P. and {Galanti}, G. and {Gammaldi}, V. and {Gargano}, F. and {Gasparrini}, D. and {Giacchino}, F. and {Giglietto}, N. and {Giordano}, F. and {Giroletti}, M. and {Green}, D. and {Grenier}, I.~A. and {Guillemot}, L. and {Guiriec}, S. and {Gustafsson}, M. and {Harding}, A.~K. and {Hays}, E. and {Hewitt}, J.~W. and {Horan}, D. and {Hou}, X. and {Jankowski}, F. and {Johnson}, R.~P. and {Johnson}, T.~J. and {Johnston}, S. and {Kataoka}, J. and {Keith}, M.~J. and {Kerr}, M. and {Kramer}, M. and {Kuss}, M. and {Latronico}, L. and {Lee}, S. -H. and {Li}, D. and {Li}, J. and {Limyansky}, B. and {Longo}, F. and {Loparco}, F. and {Lorusso}, L. and {Lovellette}, M.~N. and {Lower}, M. and {Lubrano}, P. and {Lyne}, A.~G. and {Maan}, Y. and {Maldera}, S. and {Manchester}, R.~N. and {Manfreda}, A. and {Marelli}, M. and {Mart{\'\i}-Devesa}, G. and {Mazziotta}, M.~N. and {McEnery}, J.~E. and {Mereu}, I. and {Michelson}, P.~F. and {Mickaliger}, M. and {Mitthumsiri}, W. and {Mizuno}, T. and {Moiseev}, A.~A. and {Monzani}, M.~E. and {Morselli}, A. and {Negro}, M. and {Nemmen}, R. and {Nieder}, L. and {Nuss}, E. and {Omodei}, N. and {Orienti}, M. and {Orlando}, E. and {Ormes}, J.~F. and {Palatiello}, M. and {Paneque}, D. and {Panzarini}, G. and {Parthasarathy}, A. and {Persic}, M. and {Pesce-Rollins}, M. and {Pillera}, R. and {Poon}, H. and {Porter}, T.~A. and {Possenti}, A. and {Principe}, G. and {Rain{\`o}}, S. and {Rando}, R. and {Ransom}, S.~M. and {Ray}, P.~S. and {Razzano}, M. and {Razzaque}, S. and {Reimer}, A. and {Reimer}, O. and {Renault-Tinacci}, N. and {Romani}, R.~W. and {S{\'a}nchez-Conde}, M. and {Parkinson}, P.~M. Saz and {Scotton}, L. and {Serini}, D. and {Sgr{\`o}}, C. and {Shannon}, R. and {Sharma}, V. and {Shen}, Z. and {Siskind}, E.~J. and {Spandre}, G. and {Spinelli}, P. and {Stappers}, B.~W. and {Stephens}, T.~E. and {Suson}, D.~J. and {Tabassum}, S. and {Tajima}, H. and {Tak}, D. and {Theureau}, G. and {Thompson}, D.~J. and {Tibolla}, O. and {Torres}, D.~F. and {Valverde}, J. and {Venter}, C. and {Wadiasingh}, Z. and {Wang}, N. and {Wang}, N. and {Wang}, P. and {Weltevrede}, P. and {Wood}, K. and {Yan}, J. and {Zaharijas}, G. and {Zhang}, C. and {Zhu}, W.},
        title = "{The Third Fermi Large Area Telescope Catalog of Gamma-Ray Pulsars}",
      journal = {\apj},
         year = 2023,
        month = dec,
       volume = {958},
       number = {2},
          eid = {191},
        pages = {191},
          doi = {10.3847/1538-4357/acee67},
archivePrefix = {arXiv},
       eprint = {2307.11132},
 primaryClass = {astro-ph.HE},
       adsurl = {https://ui.adsabs.harvard.edu/abs/2023ApJ...958..191S}
}

@ARTICLE{Albert2023,
       author = {{Albert}, A. and {Alfaro}, R. and {Arteaga-Vel{\'a}zquez}, J.~C. and {Ayala Solares}, H.~A. and {Belmont-Moreno}, E. and {Capistr{\'a}n}, T. and {Carrami{\~n}ana}, A. and {Casanova}, S. and {Cotzomi}, J. and {Couti{\~n}o De Le{\'o}n}, S. and {De la Fuente}, E. and {de Le{\'o}n}, C. and {Diaz Hernandez}, R. and {DuVernois}, M.~A. and {D{\'\i}az-V{\'e}lez}, J.~C. and {Espinoza}, C. and {Fan}, K.~L. and {Fraija}, N. and {Fang}, K. and {Garc{\'\i}a-Gonz{\'a}lez}, J.~A. and {Garfias}, F. and {Jardin-Blicq}, A. and {Gonz{\'a}lez}, M.~M. and {Goodman}, J.~A. and {Harding}, J.~P. and {Hernandez}, S. and {Huang}, D. and {Hueyotl-Zahuantitla}, F. and {H{\"u}ntemeyer}, P. and {Iriarte}, A. and {Joshi}, V. and {Lara}, A. and {Lee}, J. and {Le{\'o}n Vargas}, H. and {Linnemann}, J.~T. and {Longinotti}, A.~L. and {Luis-Raya}, G. and {Malone}, K. and {Martinez}, O. and {Mart{\'\i}nez-Castro}, J. and {Matthews}, J.~A. and {Morales-Soto}, J.~A. and {Moreno}, E. and {Mostaf{\'a}}, M. and {Nayerhoda}, A. and {Nellen}, L. and {Newbold}, M. and {Nisa}, M.~U. and {P{\'e}rez Araujo}, Y. and {Son}, Y. and {P{\'e}rez-P{\'e}rez}, E.~G. and {Rho}, C.~D. and {Rosa-Gonz{\'a}lez}, D. and {Sandoval}, A. and {Schneider}, M. and {Serna-Franco}, J. and {Smith}, A.~J. and {Springer}, R.~W. and {Tollefson}, K. and {Torres}, I. and {Torres-Escobedo}, R. and {Wang}, X. and {Whitaker}, K. and {Willox}, E. and {Zhou}, H. and {HAWC Collaboration}},
        title = "{HAWC Detection of a TeV Halo Candidate Surrounding a Radio-quiet Pulsar}",
      journal = {\apjl},
         year = 2023,
        month = feb,
       volume = {944},
       number = {2},
          eid = {L29},
        pages = {L29},
          doi = {10.3847/2041-8213/acb5ee},
archivePrefix = {arXiv},
       eprint = {2301.04646},
 primaryClass = {astro-ph.HE},
       adsurl = {https://ui.adsabs.harvard.edu/abs/2023ApJ...944L..29A}
}

@ARTICLE{Yao2017,
       author = {{Yao}, J.~M. and {Manchester}, R.~N. and {Wang}, N.},
        title = "{Determination of the Sun's offset from the Galactic plane using pulsars}",
      journal = {\mnras},
         year = 2017,
        month = jul,
       volume = {468},
       number = {3},
        pages = {3289-3294},
          doi = {10.1093/mnras/stx729},
archivePrefix = {arXiv},
       eprint = {1704.01272},
 primaryClass = {astro-ph.SR},
       adsurl = {https://ui.adsabs.harvard.edu/abs/2017MNRAS.468.3289Y}
}

@ARTICLE{Nice2013,
       author = {{Nice}, D.~J. and {Altiere}, E. and {Bogdanov}, S. and {Cordes}, J.~M. and {Farrington}, D. and {Hessels}, J.~W.~T. and {Kaspi}, V.~M. and {Lyne}, A.~G. and {Popa}, L. and {Ransom}, S.~M. and {Sanpa-arsa}, S. and {Stappers}, B.~W. and {Wang}, Y. and {Allen}, B. and {Bhat}, N.~D.~R. and {Brazier}, A. and {Camilo}, F. and {Champion}, D.~J. and {Chatterjee}, S. and {Crawford}, F. and {Deneva}, J.~S. and {Desvignes}, G. and {Freire}, P.~C.~C. and {Jenet}, F.~A. and {Knispel}, B. and {Lazarus}, P. and {Lee}, K.~J. and {van Leeuwen}, J. and {Lorimer}, D.~R. and {Lynch}, R. and {McLaughlin}, M.~A. and {Scholz}, P. and {Siemens}, X. and {Stairs}, I.~H. and {Stovall}, K. and {Venkataraman}, A. and {Zhu}, W.},
        title = "{Timing and Interstellar Scattering of 35 Distant Pulsars Discovered in the PALFA Survey}",
      journal = {\apj},
         year = 2013,
        month = jul,
       volume = {772},
       number = {1},
          eid = {50},
        pages = {50},
          doi = {10.1088/0004-637X/772/1/50},
archivePrefix = {arXiv},
       eprint = {1304.7370},
 primaryClass = {astro-ph.SR},
       adsurl = {https://ui.adsabs.harvard.edu/abs/2013ApJ...772...50N}
}

@ARTICLE{Abeysekara2017,
       author = {{Abeysekara}, A.~U. and {Albert}, A. and {Alfaro}, R. and {Alvarez}, C. and {{\'A}lvarez}, J.~D. and {Arceo}, R. and {Arteaga-Vel{\'a}zquez}, J.~C. and {Avila Rojas}, D. and {Ayala Solares}, H.~A. and {Barber}, A.~S. and {Bautista-Elivar}, N. and {Becerril}, A. and {Belmont-Moreno}, E. and {BenZvi}, S.~Y. and {Berley}, D. and {Bernal}, A. and {Braun}, J. and {Brisbois}, C. and {Caballero-Mora}, K.~S. and {Capistr{\'a}n}, T. and {Carrami{\~n}ana}, A. and {Casanova}, S. and {Castillo}, M. and {Cotti}, U. and {Cotzomi}, J. and {Couti{\~n}o de Le{\'o}n}, S. and {De Le{\'o}n}, C. and {De la Fuente}, E. and {Dingus}, B.~L. and {DuVernois}, M.~A. and {D{\'\i}az-V{\'e}lez}, J.~C. and {Ellsworth}, R.~W. and {Engel}, K. and {Enr{\'\i}quez-Rivera}, O. and {Fiorino}, D.~W. and {Fraija}, N. and {Garc{\'\i}a-Gonz{\'a}lez}, J.~A. and {Garfias}, F. and {Gerhardt}, M. and {Gonz{\'a}lez Mu{\~n}oz}, A. and {Gonz{\'a}lez}, M.~M. and {Goodman}, J.~A. and {Hampel-Arias}, Z. and {Harding}, J.~P. and {Hern{\'a}ndez}, S. and {Hern{\'a}ndez-Almada}, A. and {Hinton}, J. and {Hona}, B. and {Hui}, C.~M. and {H{\"u}ntemeyer}, P. and {Iriarte}, A. and {Jardin-Blicq}, A. and {Joshi}, V. and {Kaufmann}, S. and {Kieda}, D. and {Lara}, A. and {Lauer}, R.~J. and {Lee}, W.~H. and {Lennarz}, D. and {Vargas}, H. Le{\'o}n and {Linnemann}, J.~T. and {Longinotti}, A.~L. and {Luis Raya}, G. and {Luna-Garc{\'\i}a}, R. and {L{\'o}pez-Coto}, R. and {Malone}, K. and {Marinelli}, S.~S. and {Martinez}, O. and {Martinez-Castellanos}, I. and {Mart{\'\i}nez-Castro}, J. and {Mart{\'\i}nez-Huerta}, H. and {Matthews}, J.~A. and {Miranda-Romagnoli}, P. and {Moreno}, E. and {Mostaf{\'a}}, M. and {Nellen}, L. and {Newbold}, M. and {Nisa}, M.~U. and {Noriega-Papaqui}, R. and {Pelayo}, R. and {Pretz}, J. and {P{\'e}rez-P{\'e}rez}, E.~G. and {Ren}, Z. and {Rho}, C.~D. and {Rivi{\`e}re}, C. and {Rosa-Gonz{\'a}lez}, D. and {Rosenberg}, M. and {Ruiz-Velasco}, E. and {Salazar}, H. and {Salesa Greus}, F. and {Sandoval}, A. and {Schneider}, M. and {Schoorlemmer}, H. and {Sinnis}, G. and {Smith}, A.~J. and {Springer}, R.~W. and {Surajbali}, P. and {Taboada}, I. and {Tibolla}, O. and {Tollefson}, K. and {Torres}, I. and {Ukwatta}, T.~N. and {Vianello}, G. and {Weisgarber}, T. and {Westerhoff}, S. and {Wisher}, I.~G. and {Wood}, J. and {Yapici}, T. and {Yodh}, G. and {Younk}, P.~W. and {Zepeda}, A. and {Zhou}, H. and {Guo}, F. and {Hahn}, J. and {Li}, H. and {Zhang}, H.},
        title = "{Extended gamma-ray sources around pulsars constrain the origin of the positron flux at Earth}",
      journal = {Science},
         year = 2017,
        month = nov,
       volume = {358},
       number = {6365},
        pages = {911-914},
          doi = {10.1126/science.aan4880},
archivePrefix = {arXiv},
       eprint = {1711.06223},
 primaryClass = {astro-ph.HE},
       adsurl = {https://ui.adsabs.harvard.edu/abs/2017Sci...358..911A}
}

@ARTICLE{2022ChPhC..46c0001M,
       author = {{Ma}, Xin-Hua and {Bi}, Yu-Jiang and {Cao}, Zhen and {Chen}, Ming-Jun and {Chen}, Song-Zhan and {Cheng}, Yao-Dong and {Gong}, Guang-Hua and {Gu}, Min-Hao and {He}, Hui-Hai and {Hou}, Chao and {Huang}, Wen-Hao and {Huang}, Xing-Tao and {Liu}, Cheng and {Shchegolev}, Oleg and {Sheng}, Xiang-Dong and {Stenkin}, Yuri and {Wu}, Chao-Yong and {Wu}, Han-Rong and {Wu}, Sha and {Xiao}, Gang and {Yao}, Zhi-Guo and {Zhang}, Shou-Shan and {Zhang}, Yi and {Zuo}, Xiong},
        title = "{Chapter 1 LHAASO Instruments and Detector technology}",
      journal = {Chinese Physics C},
         year = 2022,
        month = mar,
       volume = {46},
       number = {3},
          eid = {030001},
        pages = {030001},
          doi = {10.1088/1674-1137/ac3fa6},
       adsurl = {https://ui.adsabs.harvard.edu/abs/2022ChPhC..46c0001M}
}

@ARTICLE{2021ChPhC..45h5002A,
       author = {{Aharonian}, F. and {An}, Q. and {Axikegu} and {Bai}, L.~X. and {Bai}, Y.~X. and {Bao}, Y.~W. and {Bastieri}, D. and {Bi}, X.~J. and {Bi}, Y.~J. and {Cai}, H. and {Cai}, J.~T. and {Cao}, Z. and {Cao}, Z. and {Chang}, J. and {Chang}, J.~F. and {Chang}, X.~C. and {Chen}, B.~M. and {Chen}, J. and {Chen}, L. and {Chen}, L. and {Chen}, L. and {Chen}, M.~J. and {Chen}, M.~L. and {Chen}, Q.~H. and {Chen}, S.~H. and {Chen}, S.~Z. and {Chen}, T.~L. and {Chen}, X.~L. and {Chen}, Y. and {Cheng}, N. and {Cheng}, Y.~D. and {Cui}, S.~W. and {Cui}, X.~H. and {Cui}, Y.~D. and {Dai}, B.~Z. and {Dai}, H.~L. and {Dai}, Z.~G. and {Danzengluobu} and {Della Volpe}, D. and {Piazzoli}, B. D'ettorre and {Dong}, X.~J. and {Fan}, J.~H. and {Fan}, Y.~Z. and {Fan}, Z.~X. and {Fang}, J. and {Fang}, K. and {Feng}, C.~F. and {Feng}, L. and {Feng}, S.~H. and {Feng}, Y.~L. and {Gao}, B. and {Gao}, C.~D. and {Gao}, Q. and {Gao}, W. and {Ge}, M.~M. and {Geng}, L.~S. and {Gong}, G.~H. and {Gou}, Q.~B. and {Gu}, M.~H. and {Guo}, J.~G. and {Guo}, X.~L. and {Guo}, Y.~Q. and {Guo}, Y.~Y. and {Han}, Y.~A. and {He}, H.~H. and {He}, H.~N. and {He}, J.~C. and {He}, S.~L. and {He}, X.~B. and {He}, Y. and {Heller}, M. and {Hor}, Y.~K. and {Hou}, C. and {Hou}, X. and {Hu}, H.~B. and {Hu}, S. and {Hu}, S.~C. and {Hu}, X.~J. and {Huang}, D.~H. and {Huang}, Q.~L. and {Huang}, W.~H. and {Huang}, X.~T. and {Huang}, Z.~C. and {Ji}, F. and {Ji}, X.~L. and {Jia}, H.~Y. and {Jiang}, K. and {Jiang}, Z.~J. and {Jin}, C. and {Kuleshov}, D. and {Levochkin}, K. and {Li}, B.~B. and {Li}, C. and {Li}, C. and {Li}, F. and {Li}, H.~B. and {Li}, H.~C. and {Li}, H.~Y. and {Li}, J. and {Li}, K. and {Li}, W.~L. and {Li}, X. and {Li}, X. and {Li}, X.~R. and {Li}, Y. and {Li}, Y.~Z. and {Li}, Z. and {Li}, Z. and {Liang}, E.~W. and {Liang}, Y.~F. and {Lin}, S.~J. and {Liu}, B. and {Liu}, C. and {Liu}, D. and {Liu}, H. and {Liu}, H.~D. and {Liu}, J. and {Liu}, J.~L. and {Liu}, J.~S. and {Liu}, J.~Y. and {Liu}, M.~Y. and {Liu}, R.~Y. and {Liu}, S.~M. and {Liu}, W. and {Liu}, Y.~N. and {Liu}, Z.~X. and {Long}, W.~J. and {Lu}, R. and {Lv}, H.~K. and {Ma}, B.~Q. and {Ma}, L.~L. and {Ma}, X.~H. and {Mao}, J.~R. and {Masood}, A. and {Mitthumsiri}, W. and {Montaruli}, T. and {Nan}, Y.~C. and {Pang}, B.~Y. and {Pattarakijwanich}, P. and {Pei}, Z.~Y. and {Qi}, M.~Y. and {Qiao}, B.~Q. and {Ruffolo}, D. and {Rulev}, V. and {S{\'a}iz}, A. and {Shao}, L. and {Shchegolev}, O. and {Sheng}, X.~D. and {Shi}, J.~R. and {Song}, H.~C. and {Stenkin}, Yu. V. and {Stepanov}, V. and {Sun}, Q.~N. and {Sun}, X.~N. and {Sun}, Z.~B. and {Tam}, P.~H.~T. and {Tang}, Z.~B. and {Tian}, W.~W. and {Wang}, B.~D. and {Wang}, C. and {Wang}, H. and {Wang}, H.~G. and {Wang}, J.~C. and {Wang}, J.~S. and {Wang}, L.~P. and {Wang}, L.~Y. and {Wang}, R.~N. and {Wang}, W. and {Wang}, W. and {Wang}, X.~G. and {Wang}, X.~J. and {Wang}, X.~Y. and {Wang}, Y.~D. and {Wang}, Y.~J. and {Wang}, Y.~P. and {Wang}, Z. and {Wang}, Z. and {Wang}, Z.~H. and {Wang}, Z.~X. and {Wei}, D.~M. and {Wei}, J.~J. and {Wei}, Y.~J. and {Wen}, T. and {Wu}, C.~Y. and {Wu}, H.~R. and {Wu}, S. and {Wu}, W.~X. and {Wu}, X.~F. and {Xi}, S.~Q. and {Xia}, J. and {Xia}, J.~J. and {Xiang}, G.~M. and {Xiao}, G. and {Xiao}, H.~B. and {Xin}, G.~G. and {Xin}, Y.~L. and {Xing}, Y. and {Xu}, D.~L. and {Xu}, R.~X. and {Xue}, L.},
    title = "{Performance of LHAASO-WCDA and observation of the Crab Nebula as a standard candle}",
    journal = {Chinese Physics C},
         year = 2021,
        month = aug,
       volume = {45},
       number = {8},
          eid = {085002},
        pages = {085002},
          doi = {10.1088/1674-1137/ac041b},
       adsurl = {https://ui.adsabs.harvard.edu/abs/2021ChPhC..45h5002A}
}

@ARTICLE{2021ChPhC..45b5002A,
       author = {{Aharonian}, F. and {An}, Q. and {Axikegu} and {Bai}, L.~X. and {Bai}, Y.~X. and {Bao}, Y.~W. and {Bastieri}, D. and {Bi}, X.~J. and {Bi}, Y.~J. and {Cai}, H. and {Cai}, J.~T. and {Cao}, Z. and {Cao}, Z. and {Chang}, J. and {Chang}, J.~F. and {Chang}, X.~C. and {Chen}, B.~M. and {Chen}, J. and {Chen}, L. and {Chen}, L. and {Chen}, L. and {Chen}, M.~J. and {Chen}, M.~L. and {Chen}, Q.~H. and {Chen}, S.~H. and {Chen}, S.~Z. and {Chen}, T.~L. and {Chen}, X.~L. and {Chen}, Y. and {Cheng}, N. and {Cheng}, Y.~D. and {Cui}, S.~W. and {Cui}, X.~H. and {Cui}, Y.~D. and {Dai}, B.~Z. and {Dai}, H.~L. and {Dai}, Z.~G. and {Danzengluobu} and {Della Volpe}, D. and {Piazzoli}, B. D'ettorre and {Dong}, X.~J. and {Fan}, J.~H. and {Fan}, Y.~Z. and {Fan}, Z.~X. and {Fang}, J. and {Fang}, K. and {Feng}, C.~F. and {Feng}, L. and {Feng}, S.~H. and {Feng}, Y.~L. and {Gao}, B. and {Gao}, C.~D. and {Gao}, Q. and {Gao}, W. and {Ge}, M.~M. and {Geng}, L.~S. and {Gong}, G.~H. and {Gou}, Q.~B. and {Gu}, M.~H. and {Guo}, J.~G. and {Guo}, X.~L. and {Guo}, Y.~Q. and {Guo}, Y.~Y. and {Han}, Y.~A. and {He}, H.~H. and {He}, H.~N. and {He}, J.~C. and {He}, S.~L. and {He}, X.~B. and {He}, Y. and {Heller}, M. and {Hor}, Y.~K. and {Hou}, C. and {Hou}, X. and {Hu}, H.~B. and {Hu}, S. and {Hu}, S.~C. and {Hu}, X.~J. and {Huang}, D.~H. and {Huang}, Q.~L. and {Huang}, W.~H. and {Huang}, X.~T. and {Huang}, Z.~C. and {Ji}, F. and {Ji}, X.~L. and {Jia}, H.~Y. and {Jiang}, K. and {Jiang}, Z.~J. and {Jin}, C. and {Kuleshov}, D. and {Levochkin}, K. and {Li}, B.~B. and {Li}, C. and {Li}, C. and {Li}, F. and {Li}, H.~B. and {Li}, H.~C. and {Li}, H.~Y. and {Li}, J. and {Li}, K. and {Li}, W.~L. and {Li}, X. and {Li}, X. and {Li}, X.~R. and {Li}, Y. and {Li}, Y.~Z. and {Li}, Z. and {Li}, Z. and {Liang}, E.~W. and {Liang}, Y.~F. and {Lin}, S.~J. and {Liu}, B. and {Liu}, C. and {Liu}, D. and {Liu}, H. and {Liu}, H.~D. and {Liu}, J. and {Liu}, J.~L. and {Liu}, J.~S. and {Liu}, J.~Y. and {Liu}, M.~Y. and {Liu}, R.~Y. and {Liu}, S.~M. and {Liu}, W. and {Liu}, Y.~N. and {Liu}, Z.~X. and {Long}, W.~J. and {Lu}, R. and {Lv}, H.~K. and {Ma}, B.~Q. and {Ma}, L.~L. and {Ma}, X.~H. and {Mao}, J.~R. and {Masood}, A. and {Mitthumsiri}, W. and {Montaruli}, T. and {Nan}, Y.~C. and {Pang}, B.~Y. and {Pattarakijwanich}, P. and {Pei}, Z.~Y. and {Qi}, M.~Y. and {Ruffolo}, D. and {Rulev}, V. and {S{\'a}iz}, A. and {Shao}, L. and {Shchegolev}, O. and {Sheng}, X.~D. and {Shi}, J.~R. and {Song}, H.~C. and {Stenkin}, Yu. V. and {Stepanov}, V. and {Sun}, Q.~N. and {Sun}, X.~N. and {Sun}, Z.~B. and {Tam}, P.~H.~T. and {Tang}, Z.~B. and {Tian}, W.~W. and {Wang}, B.~D. and {Wang}, C. and {Wang}, H. and {Wang}, H.~G. and {Wang}, J.~C. and {Wang}, J.~S. and {Wang}, L.~P. and {Wang}, L.~Y. and {Wang}, R.~N. and {Wang}, W. and {Wang}, W. and {Wang}, X.~G. and {Wang}, X.~J. and {Wang}, X.~Y. and {Wang}, Y.~D. and {Wang}, Y.~J. and {Wang}, Y.~P. and {Wang}, Z. and {Wang}, Z. and {Wang}, Z.~H. and {Wang}, Z.~X. and {Wei}, D.~M. and {Wei}, J.~J. and {Wei}, Y.~J. and {Wen}, T. and {Wu}, C.~Y. and {Wu}, H.~R. and {Wu}, S. and {Wu}, W.~X. and {Wu}, X.~F. and {Xi}, S.~Q. and {Xia}, J. and {Xia}, J.~J. and {Xiang}, G.~M. and {Xiao}, G. and {Xiao}, H.~B. and {Xin}, G.~G. and {Xin}, Y.~L. and {Xing}, Y. and {Xu}, D.~L. and {Xu}, R.~X. and {Xue}, L. and {Yan}, D.~H.},
        title = "{Observation of the Crab Nebula with LHAASO-KM2A - a performance study}",
      journal = {Chinese Physics C},
         year = 2021,
        month = feb,
       volume = {45},
       number = {2},
          eid = {025002},
        pages = {025002},
          doi = {10.1088/1674-1137/abd01b},
archivePrefix = {arXiv},
       eprint = {2010.06205},
 primaryClass = {astro-ph.HE},
       adsurl = {https://ui.adsabs.harvard.edu/abs/2021ChPhC..45b5002A}
}

@ARTICLE{2004ApJ...603..355F,
       author = {{Fleysher}, R. and {Fleysher}, L. and {Nemethy}, P. and {Mincer}, A.~I. and {Haines}, T.~J.},
        title = "{Tests of Statistical Significance and Background Estimation in Gamma-Ray Air Shower Experiments}",
      journal = {\apj},
         year = 2004,
        month = mar,
       volume = {603},
       number = {1},
        pages = {355-362},
          doi = {10.1086/381384},
archivePrefix = {arXiv},
       eprint = {astro-ph/0306015},
 primaryClass = {astro-ph},
       adsurl = {https://ui.adsabs.harvard.edu/abs/2004ApJ...603..355F}
}

@ARTICLE{wilks1938large,
  title={The large-sample distribution of the likelihood ratio for testing composite hypotheses},
  author={Wilks, Samuel S},
  journal={The annals of mathematical statistics},
  volume={9},
  number={1},
  pages={60--62},
  year={1938},
  publisher={JSTOR}
}

@article{cao2025diffusewcda,
  title={Measurement of Very-High-Energy Diffuse Gamma-Ray Emissions from the Galactic Plane with LHAASO-WCDA},
  author={{LHAASO Collaboration}},
  journal={Physical Review Letters},
  volume={134},
  pages={081002},
  year={2025},
  doi={10.1103/PhysRevLett.134.081002}
}

@article{aghanim2016planck,
  title={Planck intermediate results-XLVIII. Disentangling Galactic dust emission and cosmic infrared background anisotropies},
  author={Aghanim, N and Ashdown, Mark and Aumont, J and Baccigalupi, Carlo and Ballardini, Mario and Banday, AJ and Barreiro, RB and Bartolo, Nicola and Basak, Suman and Benabed, K and others},
  journal={Astronomy \& Astrophysics},
  volume={596},
  pages={A109},
  year={2016},
  publisher={EDP sciences}
}

@article{manchester2005australia,
  title={The Australia telescope national facility pulsar catalogue},
  author={Manchester, R Nꎬ and Hobbs, G Bꎬ and Teoh, Aꎬ and Hobbs, M\_},
  journal={The Astronomical Journal},
  volume={129},
  number={4},
  pages={1993},
  year={2005},
  publisher={IOP Publishing}
}

@article{ballet2023fermi,
  title={Fermi Large Area Telescope fourth source catalog data release 4 (4FGL-DR4)},
  author={Ballet, J and Bruel, P and Burnett, TH and Lott, B and Fermi-LAT Collaboration and others},
  journal={arXiv preprint arXiv:2307.12546},
  year={2023}
}

@article{abdollahi2022incremental,
  title={Incremental fermi large area telescope fourth source catalog},
  author={Abdollahi, Soheila and Acero, Fabio and Baldini, Luca and Ballet, Jean and Bastieri, Denis and Bellazzini, Ronaldo and Berenji, Bijan and Berretta, Alessandra and Bissaldi, Elisabetta and Blandford, Roger D and others},
  journal={The Astrophysical Journal Supplement Series},
  volume={260},
  number={2},
  pages={53},
  year={2022},
  publisher={IOP Publishing}
}

@ARTICLE{2008ICRC....3.1341W,
author = {{Wakely}, S.~P. and {Horan}, D.},
title = "{TeVCat: An online catalog for Very High Energy Gamma-Ray Astronomy}",
journal = {International Cosmic Ray Conference},
year = 2008,
volume = 3,
pages = {1341-1344},
adsurl = {http://adsabs.harvard.edu/abs/2008ICRC....3.1341W}
}

@ARTICLE{2025JApA...46...14G,
       author = {{Green}, D.~A.},
        title = "{An updated catalogue of 310 Galactic supernova remnants and their statistical properties}",
      journal = {Journal of Astrophysics and Astronomy},
         year = 2025,
        month = jan,
       volume = {46},
       number = {1},
          eid = {14},
        pages = {14},
          doi = {10.1007/s12036-024-10038-4},
archivePrefix = {arXiv},
       eprint = {2411.03367},
 primaryClass = {astro-ph.GA},
       adsurl = {https://ui.adsabs.harvard.edu/abs/2025JApA...46...14G}
}

@article{aharonian2021extended,
  title={Extended very-high-energy gamma-ray emission surrounding PSR J 0622+ 3749 observed by LHAASO-KM2A},
  author={Aharonian, F and An, Q and Axikegu and Bai, LX and Bai, YX and Bao, YW and Bastieri, D and Bi, XJ and Bi, YJ and Cai, H and others},
  journal={Physical Review Letters},
  volume={126},
  number={24},
  pages={241103},
  year={2021},
  publisher={APS}
}

@article{liddle2007information,
  title={Information criteria for astrophysical model selection},
  author={Liddle, Andrew R},
  journal={Monthly Notices of the Royal Astronomical Society: Letters},
  volume={377},
  number={1},
  pages={L74--L78},
  year={2007},
  publisher={Blackwell Science Ltd Oxford, UK}
}

@article{smith2023third,
  title={The third Fermi Large Area Telescope catalog of gamma-ray pulsars},
  author={Smith, David A and Abdollahi, S and Ajello, M and Bailes, M and Baldini, L and Ballet, J and Baring, MG and Bassa, C and Gonzalez, J Becerra and Bellazzini, R and others},
  journal={The Astrophysical Journal},
  volume={958},
  number={2},
  pages={191},
  year={2023},
  publisher={IOP Publishing}
}

@article{zheng2024finding,
  title={Finding Candidate TeV Halos among Very-high-energy Sources},
  author={Zheng, Dong and Wang, Zhongxiang},
  journal={The Astrophysical Journal},
  volume={968},
  number={2},
  pages={117},
  year={2024},
  publisher={IOP Publishing}
}

@article{dame2001milky,
  title={The Milky Way in Molecular Clouds: A New Complete COSurvey},
  author={Dame, Thomas M and Hartmann, Dap and Thaddeus, P},
  journal={The Astrophysical Journal},
  volume={547},
  number={2},
  pages={792},
  year={2001},
  publisher={IOP Publishing}
}

@article{evoli2018self,
  title={Self-generated cosmic-ray confinement in TeV halos: Implications for TeV $\gamma$-ray emission and the positron excess},
  author={Evoli, Carmelo and Linden, Tim and Morlino, Giovanni},
  journal={Physical Review D},
  volume={98},
  number={6},
  pages={063017},
  year={2018},
  publisher={APS}
}

@article{fang2019possible,
  title={Possible origin of the slow-diffusion region around Geminga},
  author={Fang, Kun and Bi, Xiao-Jun and Yin, Peng-Fei},
  journal={Monthly Notices of the Royal Astronomical Society},
  volume={488},
  number={3},
  pages={4074--4080},
  year={2019},
  publisher={Oxford University Press}
}

@article{yan2022prospect,
  title={Prospect of detecting TeV halos with LHAASO: In the framework of the anisotropic diffusion model. arXiv e-prints},
  author={Yan, K and Liu, RY and Chen, SZ and Wang, XY},
  journal={arXiv preprint arXiv:2205.14563},
  volume={2205},
  year={2022}
}

@article{zabalza2015naima,
  title={naima: a Python package for inference of relativistic particle energy distributions from observed nonthermal spectra},
  author={Zabalza, V{\'\i}ctor},
  journal={arXiv preprint arXiv:1509.03319},
  year={2015}
}
